\documentclass[sigconf]{acmart}
\AtBeginDocument{%
  }

\setcopyright{acmlicensed}
\copyrightyear{2027}
\acmYear{2027}
\setcopyright{cc}
\setcctype{by}
\acmConference[CHI '27]{Proceedings of the 2027 CHI Conference on Human Factors in Computing Systems}{May 10--14, 2027}{Pittsburgh, PA, USA}
\acmBooktitle{Proceedings of the 2027 CHI Conference on Human Factors in Computing Systems (CHI '27), May 10--14, 2027, Pittsburgh, PA, USA}
\acmDOI{10.1145/3856830.3876655}
\acmISBN{979-8-4007-3071-9/2027/05}

\usepackage{tabularx}
\usepackage{booktabs}
\usepackage{xcolor}
\usepackage{soul}
\definecolor{orange}{HTML}{FACD5A}
\sethlcolor{orange}

\begin{document}

\title{``I Can Make Anything'': How Vibe Coding Shapes Co-Design Dynamics with Children}

\author{Daeun Hwang}
\affiliation{%
  \institution{University of Washington}
  \city{Seattle}
  \country{United States}}
\email{hdaeun@uw.edu}

\author{Michele Newman}
\affiliation{%
  \institution{University of Washington}
  \city{Seattle}
  \country{United States}}

\author{Zhiyu (Alex) Zhang}
\affiliation{%
  \institution{University of Washington}
  \city{Seattle}
  \country{United States}}

\author{Jingyuan (Catherine) Fu}
\affiliation{%
  \institution{University of Washington}
  \city{Seattle}
  \country{United States}}

\author{Jin Ha Lee}
\affiliation{%
  \institution{University of Washington}
  \city{Seattle}
  \country{United States}}

\author{Jason Yip}
\affiliation{%
  \institution{University of Washington}
  \city{Seattle}
  \country{United States}}

\renewcommand{\shortauthors}{Hwang et al.}

\begin{abstract}
Children in co-design encounter a gap between their design ideas and what they can build. Bridging this gap often required adult technical mediation, which limited children's ability to direct the artifact. We present a five-session exploratory study incorporating vibe coding into co-design with children ages 6-11 at an intergenerational design group. Children directed artifact creation through natural language, while adults reorganized their roles around children's directive control. The gap between children's ideas and the artifact came from how the AI interpreted their words instead of what children could build. System imprecision, visual mismatch, and modality constraints introduced challenges that required adults' relational support. This work contributes: an exploratory framework describing how vibe coding's technical properties shaped adult-child relational dynamics, and strategies children developed without explicit instruction to work with AI, a theoretical examination of how prior co-design models apply with AI-mediated execution, and practical guidance for vibe coding in co-design.
\end{abstract}

\ccsdesc[500]{Human-centered computing~Collaborative interaction}
\ccsdesc[300]{Human-centered computing~Empirical studies in HCI}

\keywords{Vibe coding, participatory design, co-design, children, generative AI}

\begin{teaserfigure}\includegraphics[width=\textwidth]{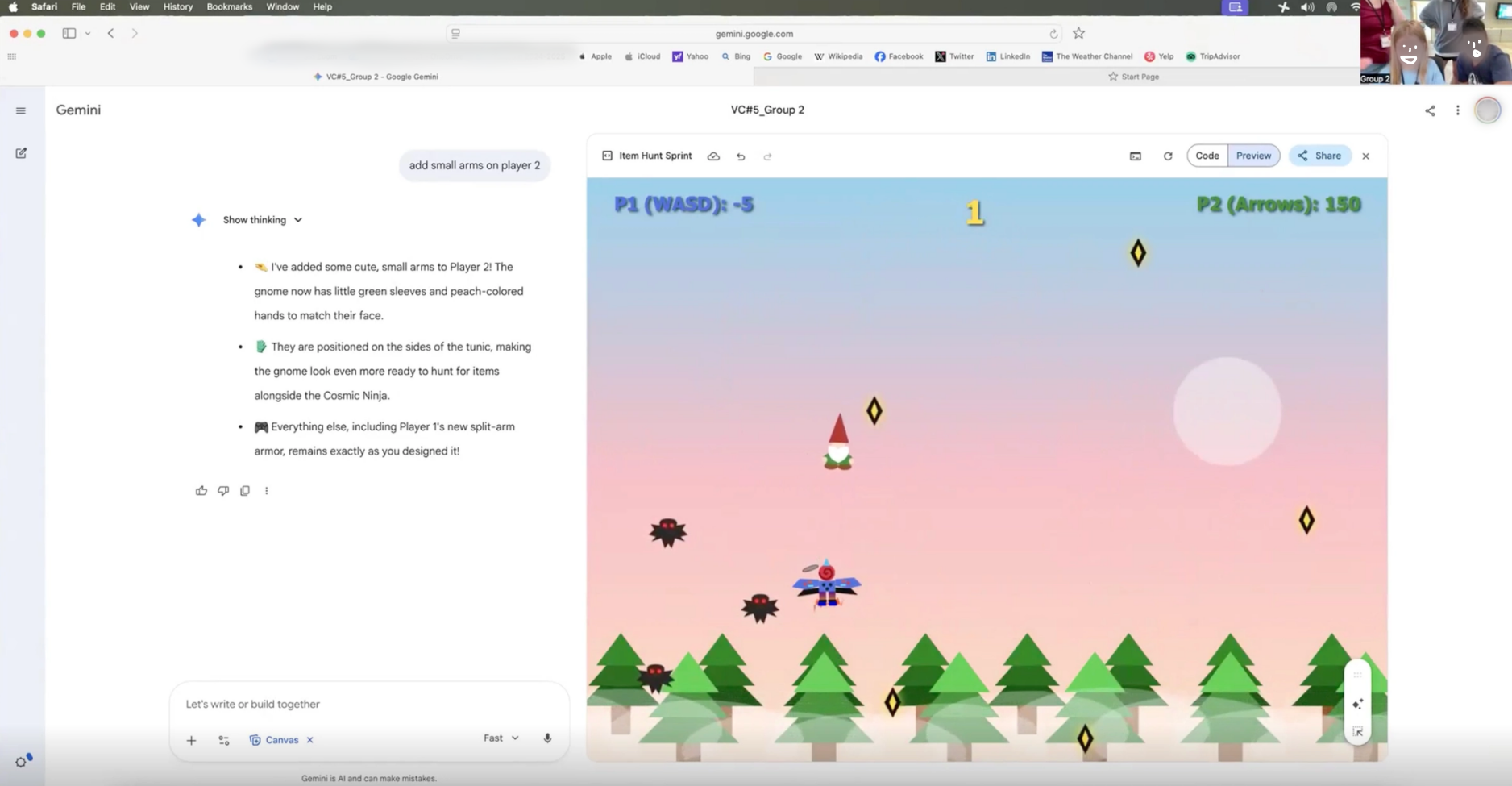}
  \caption{Two child participants play a multiplayer game they created through vibe coding, with a facilitator and an observer supporting in the background.}
  \Description{Two children play a multiplayer game they created using vibe coding, while a facilitator and observer watch in the background.}
  \label{fig:teaser}
\end{teaserfigure}

\maketitle

\section{Introduction}
Cooperative Inquiry is a form of collaborative design (co-design) that brings together adult and child participants to design collaboratively, positioning children as active equal design partners rather than passive consumers of technologies \cite{druin1999cooperative, yip2017examining}. In this paper, co-design refers to this Cooperative Inquiry practice, with children and adults participating as design partners. In co-design with children, the equality of this partnership depends on whether children can actively direct what they design \cite{iivari2018empowering, druin1999cooperative}. In practice, this means empowering children to make core decisions about how an artifact looks and functions throughout the entire design process \cite{gaye2011beyond, korfiatis2021participation}, allowing them to inhabit the child-as-protagonist role \cite{iversen2017child, iivari2018empowering}, where children shape the direction and outcome of their design directly. 

However, high-fidelity implementation has remained an exception where technical complexity requires adults to take over. Children in co-design activities have faced a persistent implementation gap where their design intent exceeds their technical execution abilities \cite{gelderblom2009ten}. Prior technologies have attempted to lower this barrier. Block-based programming interfaces like Scratch \cite{resnick2009scratch, maloney2010scratch, wolz2008scratch} and simplified interfaces like ScratchJr \cite{flannery2013} and HANDS \cite{pane2002using} address these barriers only partially, and children in co-design have continued to rely on adult facilitators for technical implementation \cite{silva2023buttons, gelderblom2009ten}. When adults build digital tools on behalf of children, children may lose a sense of authorship, perceiving the final artifact as something made for them, and not by them \cite{iivari2018empowering, iversen2017child}. 

The recent emergence of vibe coding, an AI-mediated development practice of using natural language prompts to generate functional applications \cite{pimenova2025good}, offers a potential pathway to support children in these more high fidelity design tasks. Instead of syntax-based programming languages (e.g., Python), vibe coding uses natural language, which children already use to express their ideas. As a result, vibe coding raises the question of how adult participation in co-design changes when the AI builds what children describe, and how children exercise control over the artifact being built.

Recent work has examined vibe coding in co-design contexts with adults \cite{kim2026nurses} and in children’s programming education \cite{si2026exploring}. Despite its potential for novice designers, its effects on children's psychological ownership, computational agency, and collaborative dynamics in co-design with children remain unknown. To examine these dynamics, we draw on three constructs: psychological ownership, referring to the subjective sense that an artifact belongs to oneself \cite{pierce2001toward, pierce2003state}; computational agency, referring to the capacity to direct and shape computational outputs to fulfill one's design intentions, building on Voysey et al.'s definition of agency \cite{voysey2026agency}; and collaborative dynamics, referring to the relational patterns of roles, power, and attribution that emerge among participants in co-design with children \cite{yip2017examining, iivari2018empowering}. 


To better understand how vibe coding influences co-design relationships between children and adults, we designed an exploratory qualitative study with five co-design sessions and post-session interviews. First, we incorporated vibe coding into four co-design sessions using Cooperative Inquiry techniques \cite{druin1999cooperative, yip2017examining}. Second, we used low-fidelity prototyping (Bags-of-Stuff \cite{yip2013brownies}) in another co-design session to examine children’s mental models of vibe coding. Finally, we conducted post-session interviews with both children and adult participants. 

Our study explored these questions with children ages 6 to 11 at an intergenerational design group, \textit{KidsTeam UW}, and its established design practice through Cooperative Inquiry provided a stable context for examining the effects of vibe coding on collaborative dynamics. 

We focused on the design partnership between children and adults; the AI's role became clear through how children came to use and describe it.

Through these sessions, we address the following research questions: 

\begin{quote}
\label{sec:RQ} 
\textbf{RQ1.} How does vibe coding affect child participants' psychological ownership and computational agency in co-design?
\\
\textbf{RQ2.} How does vibe coding, as a form of high-fidelity prototyping, influence collaborative dynamics in co-design sessions?
\\
\textbf{RQ3.} How do existing models of adult-child co-design partnership apply when vibe coding handles execution?
\end{quote}

Through these sessions and analysis, we found that children directed AI-mediated artifact creation through natural language and developed knowledge of the AI system through iterative process, while also encountering frustration, compromise, and disengagement when mismatches between their design intent and the output persisted. Children also worked as co-designers with adults and their peers, while adults moved between the roles of co-designer, troubleshooter, mediator, and translator. We then examined whether existing co-design models account for this mode of participation mediated by natural language. Our primary contributions are:

\begin{enumerate}
    \item An exploratory study and framework describing how vibe coding affected co-design dynamics with children across three parts: generative AI tool properties, relational dynamics, and children's strategies.
    \item A theoretical analysis showing how Cooperative Inquiry, the child-as-protagonist role, and the child-as-process-designer model apply when generative AI handles execution in co-design with children.
    \item Design considerations for researchers and facilitators integrating vibe coding into co-design with children.
\end{enumerate}

\section{Related Works}
\subsection{Children's Roles in Co-Design}
Grounded in the broader participatory design (PD) practice, co-design with children advocates for children as active contributors to technology development, not passive recipients. Prior studies claim that children’s perspectives and needs are distinct and thus cannot be replaced by adults alone \cite{druin1999cooperative, yip2017examining}. 

More specifically, \textit{Cooperative Inquiry (CI)} is a PD practice that emphasizes the need for creating equitable adult-child design partnerships throughout the technology development process \cite{druin1999cooperative, yip2017examining}. In these partnerships, children and adults take on multiple roles as user, tester, informant, and design partner \cite{druin2001, fails2013}. While selection of these roles depends on various circumstances of the context, Druin \cite{druin2001} also specifies that each role has its own challenges and strengths. 

Building on the design partner role, later works suggest more specific roles aimed at managing or supporting these shifts of interactions. Iversen et al. \cite{iversen2017child} define the idea of \textit{child-as-protagonist} which aims to empower children to shape technological development directly and reflect critically in their practices. Schepers et al. \cite{schepers2018rethinking} extend this by proposing the \textit{child-as-process-designer}, where children participate in the process of design itself. Placing children as protagonists is not an automatically triggered process, since how readily children adopt this role varies considerably, and sustained adult support remains necessary \cite{iivari2018empowering}. Supporting this goal requires transparent adult-child power negotiation, voluntary engagement, and intentional adult scaffolding \cite{agud2014conditions, iivari2018empowering}. It is challenging to satisfy all these conditions due to children's developmental constraints and persistent assumptions that children cannot make valid design contributions \cite{deMorais2021Children, druin2001}. 

CI \cite{druin1999cooperative} and scholars building upon its ideals \cite{iversen2017child, schepers2018rethinking, yip2017examining} positions children as full design partners, but do not explicitly specify who handles technical execution. 
Across all three models, technical execution remains a practical demand, without its effect on the partnership being addressed. Consequently, it can leave children displaced from the protagonist role at the moment their ideas materialize in digital format.
The ambiguity in attribution further complicates this ideal balance. McNally et al. \cite{mcnally2016} observed that the Idea Elaboration process, which is central to CI, makes individual contributions to shared artifacts ``\textit{somewhere between difficult and impossible to determine}'', leaving questions on personal recognition largely unresolved. Although CI intentionally embraces a collective outcome \cite{druin1999cooperative}, other literature also emphasizes that ownership requires participants to recognize their distinct contribution \cite{piercejussila2009}. Here, the difficulty of tracing individual contribution in shared product can disrupt that ownership \cite{piercejussila2009, sawyer2009distributed}. Therefore, sustaining a collaborative dynamic while preserving contribution attribution remains an open challenge for co-design. 

Above all, technical implementation has remained a structural exception where syntax complexity often requires an adult to take over, removing children from the protagonist role at the moment of artifact realization. Vibe coding tools change this condition, as they could support children's development in these roles (design partnership, protagonist, and child-as-process-designer), as well as their ownership and agency over the artifacts and the process.

\subsection{Psychological Ownership and Agency in Co-Design}
Realizing the protagonist role for children depends not only on co-design session structures, but on genuine empowerment of children to have psychological ownership over what they build \cite{juel2024sense}. \textit{Psychological ownership} refers to the sense that an object or idea, or a part of it, is one's own, for which Pierce et al. \cite{pierce2001toward,pierce2003state} propose three routes: control over an object, intimate knowledge of it, and self-investment in it. Juel et al. \cite{juel2024sense} applied this framework directly to a co-design context and found that participants form ownership in different stages of design. Therefore, ownership closely ties into the design process and also serves as a motivational factor for design participation \cite{yip2014role, van2008expressions}. 

According to Voysey et al. \mbox{\cite{voysey2026agency}}, agency refers to "the ability to act intentionally, making informed decisions and enacting them, to achieve desired outcomes." Adapting from this definition, \textit{computational agency} in this study refers to the capacity to direct and shape computational outputs to achieve one's design intentions. We examine computational agency through the decisions children made during the sessions such as what to build and whether an output was acceptable. Voysey et al. reported that HCI studies observed children's agency over AI systems in how they took control of their interaction with AI \mbox{\cite{voysey2026agency}}. This connects computational agency to control, which is one of the three routes for psychological ownership proposed by Pierce et al. \mbox{\cite{pierce2001toward, pierce2003state}}.

Furthermore, there is a direct link between the sense of agency over an action, where the result is a sense of ownership over the created object \cite{sasaki2025sense, Khan2022Phenomenological}. In a co-design context, this means that children’s sense of ownership over a designed artifact depends on whether they can exercise genuine agency throughout the whole design process \cite{juel2024sense, van2008expressions}. When adults take over the technical implementation phase entirely, they can limit all three routes to ownership at once. Control over building the artifact moves to the adult, knowledge of artifact construction stays with the adult, and the effort of building becomes the adult's \cite{Baxter2015APO, van2008expressions}. This aligns with prior co-design study showing that children's ownership over the final artifact weakens when adults retain technical control for its implementation \cite{juel2024sense}. This disruption not only compromises the motivational function of ownership \cite{van2008expressions}, but also children’s empowerment through direct control over the artifact \cite{gaye2011beyond}. Therefore, the implementation gap serves not just as a technical barrier but as a structural condition that limits ownership and agency that the protagonist role requires.

\subsection{Technical Barriers and Vibe Coding}
The implementation gap in co-design with children, where technical execution has historically been assigned to adults, has limited children’s protagonist role, along with genuine ownership and agency. Non-digital design techniques like Mixing Ideas (adults write down children's ideas next to their drawings) \cite{guha2004mixing} or Comicboarding (panels of comics meant for children to fill) \cite{hiniker2017co} depend on adults to support adapting the technique to children's abilities, such as reframing the design question \cite{hiniker2017co} or choosing techniques that accommodate children's experience \cite{walsh2013FACIT, hiniker2017co}. Digital technologies for co-design can be even more cumbersome for children. Children’s limited working memory and developmental constraints on abstract thinking restrict children's engagement with conventional programming interfaces \cite{gelderblom2009ten}. Even if adults assist alongside, the complexity of programming syntax limits children’s direct involvement \cite{SupertiPantoja2020PlayBased}. In a PD study with preschool children, Silva Neto et al. \cite{silva2023buttons} observed that children drew adults into their interfaces as helpers, as the researchers built the prototype from children's ideas.

While there are existing tools that specifically aim to lower technical barriers for children, they tend to still require a particular aspect of understanding. For instance, Scratch is a visual block-based programming platform designed to learn key computer science ideas, building interactive games and stories \cite{resnick2009scratch, maloney2010scratch, wolz2008scratch}. While Scratch removes the burden of code syntax, it still requires users to engage in algorithmic design, manage fine-grained instruction, and perform manual resolution of functional programming errors, which introduces significant cognitive load, discoverability barriers, and debugging challenges for young novices \cite{meerbaum2011habits, Garner2009Learning, stahlbauer2020scratch, tanrikulu2011users}. Other systems, such as ScratchJr \cite{flannery2013} or HANDS \cite{pane2002using}, attempt to address these developmental barriers through simplified channels. Still, they require children to structure discrete logic and work within a rigid execution interface. 

In contrast, vibe coding, a software development practice in which users prompt large language models through natural language to generate functional code, bypasses these requirements with heightened flow and experimentation over formal specification \cite{pimenova2025good}. Unlike prior tools that addressed one barrier at a time, vibe coding overcomes the barrier of syntax and interface complexity simultaneously. This changes the conditions under which psychological ownership and agency can form. 

Sarkar and Drosos \cite{sarkar2025vibe} characterize vibe coding by iterative goal satisfaction where users get to form their own goal, iteratively prompt an AI model, review and test changes, and refine prompts accordingly. Vibe coding operates with a rapid, high-iteration cycles that allow users to turn early ideas into high-fidelity working output \cite{pimenova2025good}. Kim et al. \cite{kim2026nurses} provide evidence from a participatory design context with adult participants, demonstrating how vibe coding shifted participants’ contributions from abstract problem discussion toward a concrete specification of functional outputs. Bringing AI into participatory design also raises the question of where the AI would stand among the participants. Several studies with children frame generative AI as a design partner \mbox{\cite{kargin2026ai, tandon2026prompting}}. In this work, we focus on the partnership between children and adults, and we examine how children perceived the AI's role in it.

Meanwhile, the changes vibe coding brings create pedagogical tensions that call for careful consideration. Children can also develop mental models of generative AI through repeated interaction, adapting their approaches as they encounter what the system is capable of and its limits \cite{newman2024want}. However, Si et al. \cite{si2026exploring} argue that while natural language program generation significantly lowers entry barriers for children, it can also lead to superficial engagement if children merely accept default outputs without understanding the underlying logic. Sarkar and Drosos \cite{sarkar2025vibe} also raise a similar concern, that disengagement from direct code manipulation may risk losing deep understanding that normally develops through engagement with the system structure. Beyond these concerns, how vibe coding and other AI-based coding tools affect ownership and agency when introduced into co-design with children remains empirically unexplored.

\begin{table*}[t]
\centering
\small
\setlength{\tabcolsep}{4.5pt}
\renewcommand{\arraystretch}{1.05}
\caption{Demographics of Child Participants}
\Description{A table showing demographics of 15 child participants including pseudonym, gender, age, perceived programming experience, and sessions attended. Children range in age from 6 to 11, with most reporting no prior programming experience. Those with experience mentioned Scratch or Python. Sessions attended range from DS1 through DS5, INT, and IS.}
\label{tab:child-demographics}
\begin{tabularx}{\textwidth}{l c c X l}
\toprule
\textbf{Pseudonym} & \textbf{Gender} & \textbf{Age} & \textbf{Perceived Programming Experience} & \textbf{Sessions} \\
\midrule
David     & m & 6  & None & DS1, DS2, DS4 \\
Hamin  & m & 8  & None & DS1, DS2, DS4 \\
Siloh     & f & 9  & ``I'm learning Python'' (DS1/04-09-2026) & DS1, DS2, DS4 \\
Marcos    & m & 8  & None & DS2, DS4 \\
Junia     & f & 7  & None & DS2, DS4 \\
Isaac     & m & 9  & None & DS2, DS4 \\
Sarah     & f & 7  & ``I've been played on Scratch'' (INT/05-12-2026) & DS2, DS3, DS5, INT \\
Elizabeth & f & 10 & ``I've tried it [Scratch] before but I haven't really gotten the hang of it'' (INT/05-12-2026) & DS3, INT, IS \\
Rachel    & f & 7  & None & DS3, DS4, DS5, INT \\
Micah     & m & 9  & None & DS3, DS5, INT, IS \\
Caleb     & m & 7  & ``I've done Scratch'' (INT/05-12-2026) & DS3, INT \\
Miriam     & f & 8  & None & DS3, DS4, DS5, INT \\
Josiah    & m & 6  & None & DS3, DS5, INT \\
Lydia     & f & 10 & ``Scratch once'' (INT/05-12-2026) & DS3, INT, IS \\
Gideon    & m & 11 & ``Scratch ... at school'' (INT/05-12-2026) & DS3, DS5, INT, IS \\
\bottomrule
\end{tabularx}
\end{table*}

\section{Method} 
We conducted an exploratory study consisting of five co-design sessions with \textit{KidsTeam UW}, followed by post-session interviews, to explore how vibe coding affects children’s psychological ownership and computational agency, influences collaborative dynamics in co-design, and how existing models of adult-child co-design partnership apply when vibe coding handles execution. Of the five co-design sessions, four incorporated vibe coding (DS1, DS2, DS3, and DS5), while DS4 used a low-fidelity prototyping technique (Bags-of-Stuff \cite{yip2013brownies}) to examine children’s mental models of vibe coding. We placed DS4 after three vibe coding sessions (DS1, DS2, and DS3) when every DS4 participant had participated in at least one vibe coding session, and before the final vibe coding session (DS5), to capture children's understanding and perceptions of vibe coding at that point. After all five sessions, we held a separate interview session (INT) with children and observers.

\subsection{Participants}
We conducted this study with \textit{KidsTeam UW}. We recruited child participants between the ages of 6 and 11 via approved flyers and emails through purposive sampling. This developmental stage was ideal because children could express creative ideas in natural language but generally lacked formal software syntax skills \cite{gelderblom2009ten}. \textit{KidsTeam UW} operates under a standing IRB protocol covering all co-design activities conducted within the lab setting, with prior informed parental or guardian consent and child assent from all participants. We asked children about their prior programming experience during the sessions and interviews. Nine children reported none, and six had some experience with Scratch or Python (Table \mbox{\ref{tab:child-demographics}}).

Since \textit{KidsTeam UW} participants were already accustomed to CI partnerships, this setting minimized external social friction, which allowed us to focus on how vibe coding itself shaped collaborative dynamics. The four facilitators were graduate researchers who had prior experience working with \textit{KidsTeam UW} and other groups of children. Three of them each led a group as lead facilitator, and the fourth was the lead researcher who moved between groups as an overseer. DS4 had four groups, and observers led one of them (G1). Undergraduate students and teen volunteers affiliated with \textit{KidsTeam UW} served as observers. We used random pseudonyms for all participants, while indicating adult facilitators with (F) and observers with (O). 

To form design groups for each session, we randomly assigned 1-3 children per group with 2-3 adults to maintain small group dynamics (see Appendix A for all participant demographics, group assignment, and interview participation). Among the 2-3 adults, one adult per group served as the lead facilitator, responsible for most of the typing and handling the computer, while the remaining adults served as observers who mainly took field notes and helped with facilitation when needed. 
No child participated in all five sessions, and which children attended varied session to session (see Table \ref{tab:child-demographics} for full participation attendance). 

In total, 15 children participated across the five sessions, with four facilitators and 13 observers. The number of participants reflects \textit{KidsTeam UW}’s standard cohort size for co-design studies. Nine child participants and nine observers participated in post-session interviews, which two research team members conducted using the same script (Appendix \mbox{\ref{appendix:questions}}). Interview participation was optional, so children and parents voluntarily opted in or they happened to be present at \textit{KidsTeam UW} on the day we conducted the interviews (INT/05-12-2026).


\subsection{Facilitator and Observer Preparation}
Prior to the study, adult participants had varying levels of experience with generative AI, though all had used it before. Therefore, all adult participants received a structured instructional session on vibe coding and a troubleshooting guide based on technical resources from Google Cloud \cite{google_nd_promptguide} and Anthropic \cite{anthropic_nd_skillsguide}. Lead facilitators designed each session’s activities, and observers completed a run-through of each session’s activities before each session to ensure thorough facilitation support across groups.

\subsection{Gemini Canvas}
\begin{figure}[t]
\centering
\includegraphics[width=\columnwidth]{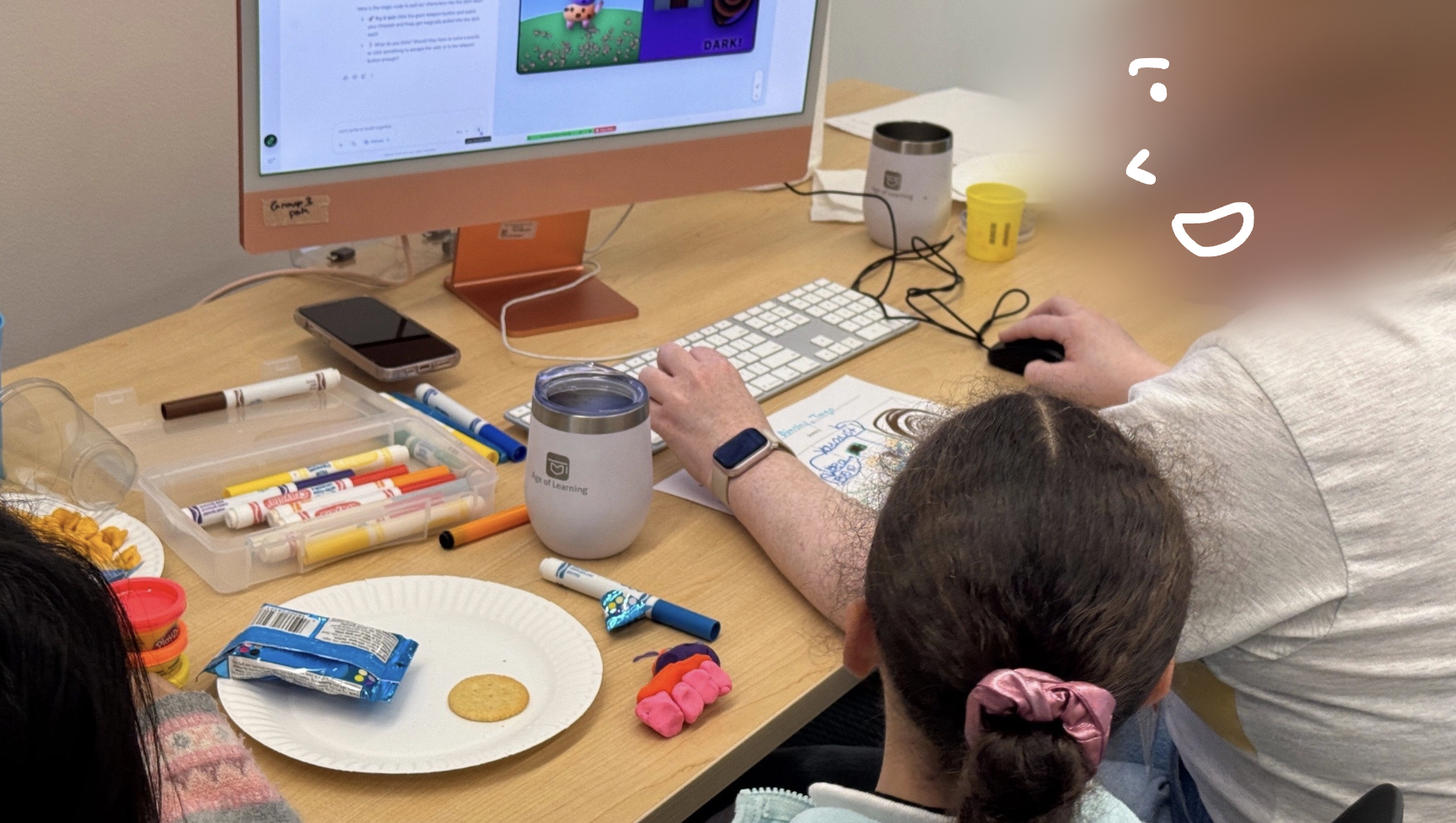}
\caption{A group of two child participants and one facilitator (left to right) working on vibe coding using Gemini Canvas (observer not shown in the image)}
\Description{A group of two child participants and facilitator sitting together in front of Mac, working on vibe coding using Gemini Canvas}
\label{fig:vcg}
\end{figure}

We used Gemini Canvas \cite{google2026gemini} with the Gemini 3.1 model for vibe coding. Gemini Canvas is a text-to-web-app prototyping environment that can generate functional HTML, CSS, and JavaScript prototypes in real time. We selected Gemini Canvas based on three functional criteria: it operated entirely in a web browser without additional installation, provided a side-by-side conversational prompting and code interface with artifact preview (shown in Figure \ref{fig:vcg}), and supported real-time iterative refinement through natural language. Among the tools we reviewed during study planning (January 2026), it was the only tool that met all these criteria. 

\subsection{Pre-prompt}
All vibe coding sessions used a system pre-prompt, which was identical across groups for each session (see Appendix \ref{appendix:prompt} for each session's pre-prompt). The DS1 pre-prompt only specified the workflow to write a product requirements document from the uploaded image beforehand, to ensure thorough app building. In DS1, Noa (O) observed that David struggled to engage with the platform because Gemini’s conversational responses were overly technical and text-heavy. From DS2, we added to the pre-prompt to write for children aged 6-11 and avoid technical jargon. From DS3, we also asked Gemini to organize its responses into short lists with emojis. For DS5, we rewrote the pre-prompt because children strongly wanted outputs to match their drawings. We also added instructions to ask clarifying questions before building, and basic game rules so that groups could finish within the given time of the session. Prior to all sessions, we also added an instruction to Gemini's saved memory to keep all content child-safe.

\begin{figure*}[t]
\centering
\includegraphics[width=\textwidth]{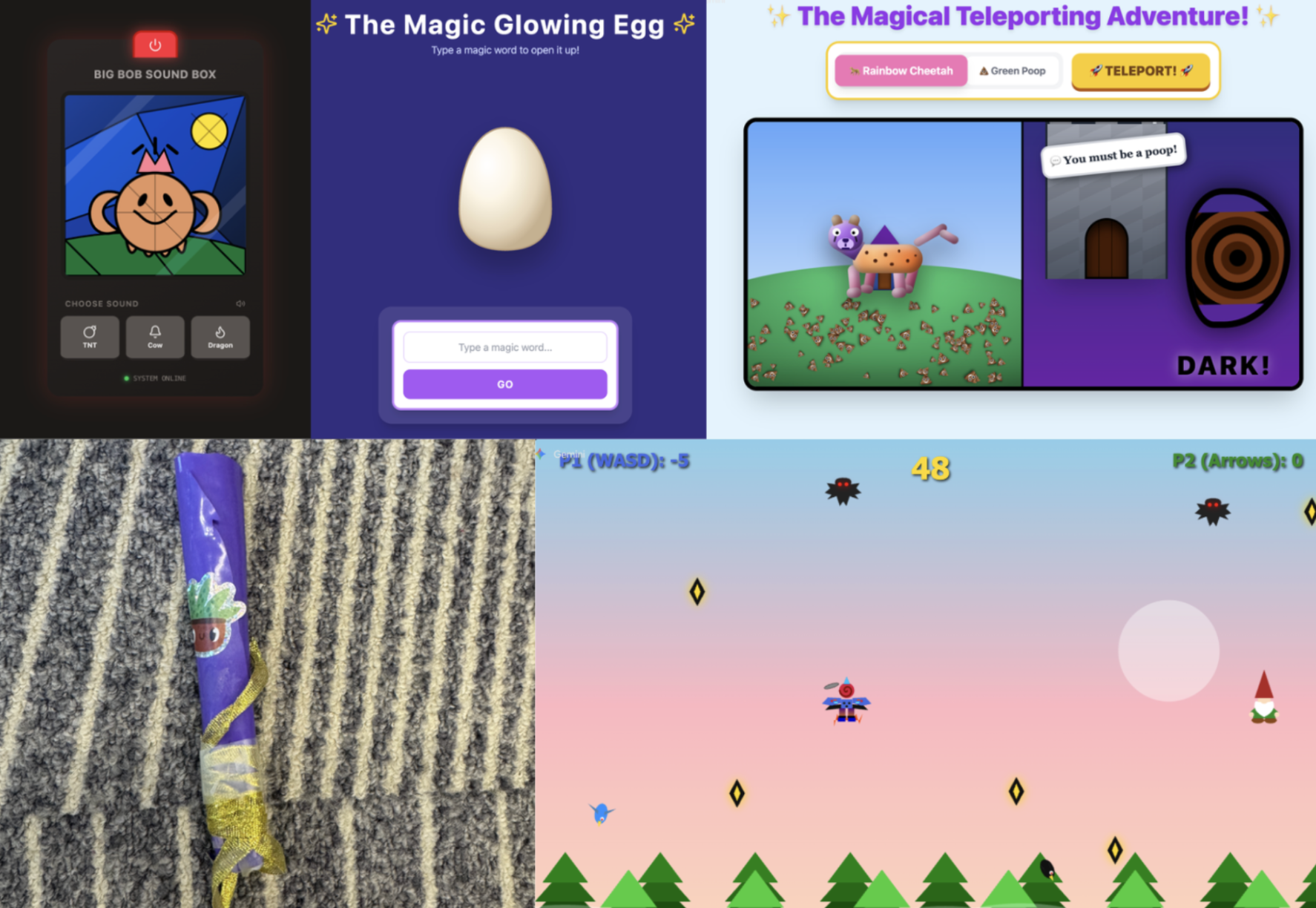}
\caption{Example of a final artifact from each session. 
DS1 - DS2 - DS3 (Top left to right), DS4 - DS5 (bottom left to right).}
\Description{Examples of final artifacts from each session: a button-activated sound box with a character (DS1), a magic glowing egg (DS2), a teleportation scene with a cheetah (DS3), a physical prototype of a vibe coding tool built from craft materials (DS4), and a two-player digital game with two birds (DS5).}
\label{fig:examp}
\end{figure*}

\subsection{Session Overview}
We designed a five-session co-design study, in which children and adults designed together as partners \cite{druin1999cooperative, yip2017examining} within \textit{KidsTeam UW}'s Cooperative Inquiry practice. We built each session around a distinct open-ended playful design challenge with increasing computational complexity, where children could decide how their artifact would look and behave within the given topic. Each session began with a brief overview and a ``question of the day'' serving as an ice-breaker and initialization for that session’s design prompt. In DS3, we also added play dough as a material children could use, after David showed more interest in his physical artifacts than in the drawing-based worksheet in DS1 and DS2. At the start of DS1, and whenever a child joined a vibe coding session for the first time, the lead facilitator opening the session described vibe coding as making something with AI. Then, we showed a quick demo by drawing a singing bear, taking a picture of the drawing, uploading it to Gemini, and changing its color with a text prompt. We checked whether children had any questions before the session began to ensure they understood what they would be doing.

For the four sessions incorporating vibe coding (DS1, DS2, DS3, and DS5), participants first engaged in a worksheet-based ideation activity adapted from the low-tech brainstorming techniques of Cooperative Inquiry such as Mixing Ideas \cite{guha2004mixing}, in which facilitators guided children through drawing their ideas using simple questions such as ``How does it look?'' and ``How does it work?''. We provided each group with markers and worksheets with guiding questions written at the top. We created a separate chat space on Gemini for each group ahead of time. All groups began vibe coding with the same pre-prompt for that session (Appendix \ref{appendix:prompt}), followed by facilitators uploading photos of the group’s worksheet. Following CI partnership practice \mbox{\cite{druin1999cooperative, yip2017examining}}, children and adults designed together in mixed groups. Within each group, adults usually typed prompts that children confirmed, and children decided what to build and whether each output was acceptable.

Session 4 (DS4) took a different format, as we set aside from vibe coding for this session and used Bags-of-Stuff \cite{yip2013brownies} to have children physically create their own version of a vibe coding tool. 

Each session lasted approximately one hour, with each group working at a spatially separated Mac station that provided access to Gemini and captured recordings of the participants and screen. After completing all design activities, participants gathered in one room again and took turns with each group presenting their artifacts (Figure \ref{fig:examp}). Table \ref{tab:sessions} shows the purpose, design prompt, guiding questions, and activity of each session.

\begin{table*}[t]
\centering
\small
\caption{Overview of the five design sessions.}
\Description{A table summarizing the five design sessions. For each session, it lists the session number and date, its purpose, the design prompt and guiding questions, and the activity. DS1 introduced vibe coding with a magical sound box, DS2 introduced conditional logic with a secret egg, DS3 introduced multi-screen architecture with a teleportation scene, DS4 used Bags-of-Stuff for children to build their own vibe coding tool, and DS5 involved building a multiplayer game.}
\label{tab:sessions}
\renewcommand{\arraystretch}{1.2}
\begin{tabularx}{\textwidth}{>{\raggedright\arraybackslash}p{0.13\textwidth} >{\raggedright\arraybackslash}X >{\raggedright\arraybackslash}X >{\raggedright\arraybackslash}X}
\toprule
\textbf{Session} & \textbf{Purpose} & \textbf{Design prompt and guiding questions} & \textbf{Activity} \\
\midrule
DS1 (04-09-2026)\newline \textit{The Magical Sound Box} &
Introduce vibe coding and establish baseline observations of how children translate their intent through vibe coding without syntax barriers. &
Design a ``magical sound box'' that has a button and makes sound when pressed.
\newline (1) What does your box and button look like? (2) What happens when you press the button? (3) What sound will the box make? &
Children sketched a box with a button on the worksheet, specifying what sound output would occur upon interaction. \\
\addlinespace
DS2 (04-23-2026)\newline \textit{The Secret Egg} &
Introduce event-triggered conditional logic and state changes within a narrative frame, and observe how children maintain directive control and troubleshoot discrepancies when handling rule-based behaviors through natural language. &
Design a secret egg with hidden behaviors: ``When we [fill in the blank], the egg [fill in the blank].'' &
Children specified actions to trigger conditions. \\
\addlinespace
DS3 (04-28-2026)\newline \textit{Teleportation} &
Introduce multi-screen architecture and observe how children coordinate design decisions across multiple interconnected spaces. &
Design two spaces and a character that would transport from one space to the other.
\newline ``What do scene 1 and scene 2 look like?'' &
Children drew both scenes on separate panels of the worksheet, detailing transition mechanisms. From this session, play dough was added as an ideation material alongside the worksheets and markers. \\
\addlinespace
DS4 (04-30-2026)\newline \textit{Make Your Own Vibe Coding Tool} &
Step away from digital screens to explore children's mental models of and reflections on vibe coding itself. &
Make your own vibe coding tool.\newline ``How do you talk to it?'' (input), ``How does it talk to you?'' (output or feedback), and ``How do you change something?'' (iterative refinement) &
Using Bags-of-Stuff \cite{yip2013brownies}, a low-tech prototyping technique with everyday arts and crafts materials such as paper, pipe cleaners, and tape, children built physical mock-ups of their own vibe coding tool after freely coming up with their own ideas. \\
\addlinespace
DS5 (05-05-2026)\newline \textit{Game Vibes Only} &
Observe how children translate complex logic and their intents after participating in at least one prior vibe coding session. &
Build a simple multiplayer game.\newline ``What do player 1, player 2, good item, bad item, and background look like?'' and ``What happens next?'' &
Children drew their players, items, and background on the worksheet before vibe coding the game. \\
\bottomrule
\end{tabularx}
\end{table*}
In addition to the five design sessions, an informal session (IS) emerged on the day of post-session interviews (INT/05-12-2026). Children who had completed the interview or were waiting for their turn independently asked facilitators if they could continue working with vibe coding. Some chose to return to their games from DS5 (Micah and Gideon, assisted by Zion (O), Salome (O), and Deborah (O)), while others who had not attended DS5 asked to build their own games through vibe coding (Elizabeth and Lydia, assisted by Abigail (O) and Rebeca (O)). As older participants (ages 9 to 11), all four typed their own prompts and sought adults' help only when they encountered system errors or persistent AI output mismatches. We recorded their video, audio, and screen activity.

\subsection{Post-session Interview (INT)}
Follow-up retrospective semi-structured interviews (INT/05-12-2026) targeted children and observers who participated in at least one of the five vibe coding co-design sessions. Each interview lasted approximately 10 to 15 minutes, taking place in-person at the lab or online via Zoom. All interviews were audio and video recorded via Zoom with participants’ consent.

\begin{figure}[t]
\centering
\includegraphics[width=\columnwidth]{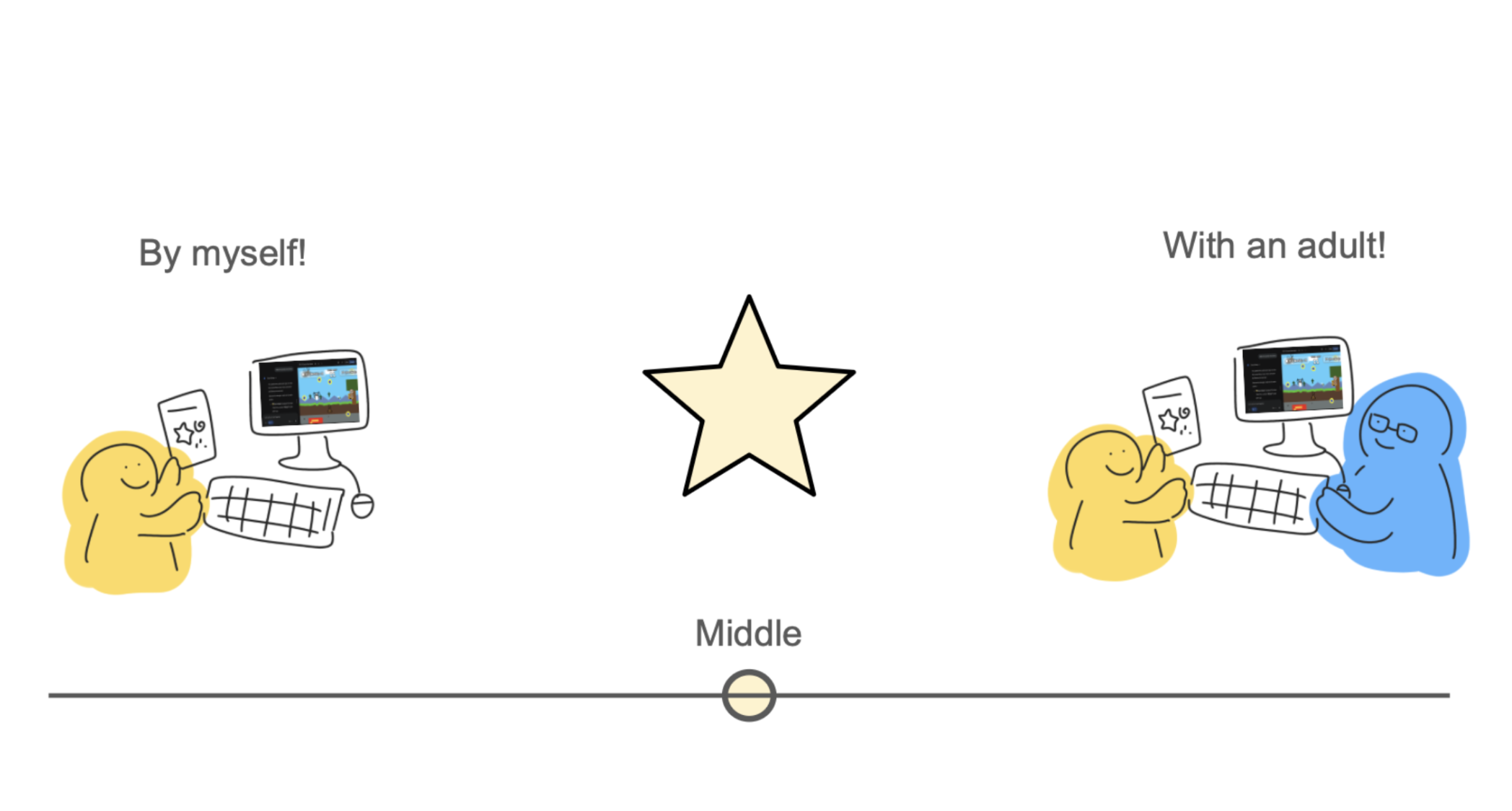}
\caption{One of the interactive sliders for the interview, asking if children would like to vibe code next time by themselves or with an adult.}
\Description{An interactive rating slider featuring a star-shaped sticker in the center, with 'by myself' on the left end and 'with an adult' on the right end.}
\label{fig:interview}
\end{figure}

For the interviews with the observers, we asked questions on their perception on vibe coding, similarities and differences between vibe coding and other co-design activities, and suggestions for integrating vibe coding into co-design with children. For children participants, we had a more in-depth step-by-step interview to explore their mental models and reflect on their experience with vibe coding in co-design. First, we showed each child screenshots of their artifacts and briefly went through the process of vibe coding they had in order to provide some recall. Then, we opened a Google Slide that contained an interactive slider to facilitate children’s responses as shown in Figure \ref{fig:interview}. For the ones participating via Zoom, we shared the screen to show accordingly.

We asked children questions like ``If someone walked in, looked at this project on the screen, and asked you who made it, what would you say?'' to explore their perception of ownership over artifacts created by vibe coding. We also asked about contribution and collaboration dynamics, what they liked and disliked about vibe coding, and their prior programming experience. The last question was to understand how they compared vibe coding with programming (Detailed interview questions for children shown in Appendix \ref{appendix:questions}).


\subsection{Data Collection and Analysis}
Data collection included session audio and video recordings, prompt logs, observer field notes, and interview recordings. We stored these data on the University of Washington's secure cloud storage, which only the research personnel could access. We transcribed the audio recordings using Alt \cite{alt2026} with device-based encryption, and coded transcriptions using Atlas.ti \cite{atlasti2026} to ensure multi-user coding. We used FigJam \cite{figma2026figjam} to organize visual data, including the photos of children’s artifacts and handwritten field notes. Before analysis, we replaced all names in transcripts and prompt logs with participant IDs. We also blurred faces in the screenshots included in this paper.

Four researchers coded the data, with each data item independently coded by rotating pairs. We resolved any discrepancies and aligned interpretations through regular consensus meetings \cite{Hill1997Guide,Hill2005Consensual}. We employed a combined inductive and deductive qualitative approach. Deductively, we drew theoretical concepts from existing literature, including psychological ownership \cite{pierce2001toward, pierce2003state}, computational agency \cite{voysey2026agency}, and collaborative dynamics \cite{yip2017examining, druin1999cooperative, iivari2018empowering} as these keywords were the center of our research questions. Inductively, we allowed new codes to emerge from the raw data, clustering recurrent behavioral patterns across sessions into descriptive categories, and connected them into several themes. The lead researcher developed an initial codebook, and then we refined it collaboratively through regular consensus meetings (Appendix B).


\section{Findings}
Our findings identify three patterns that emerged when we introduced vibe coding into co-design with children: the core technical properties vibe coding provided, the relational dynamics that shifted among participants, and the strategies children developed to direct the AI. We ground our findings in data across five co-design sessions (DS1-DS5), the post-session interviews (INT), and the informal session (IS). Section 4.1 examines how vibe coding's technical properties shaped children's participation in co-design. Section 4.2 addresses how facilitation practices and roles changed with the introduction of vibe coding. Section 4.3 details three distinct strategies that children developed while working with the AI. 

\subsection{Vibe Coding's Technical Properties in Co-Design}
Vibe coding allowed children to direct what to build by describing it out loud to adults, which fostered psychological ownership \cite{pierce2001toward, pierce2003state}
and computational agency \cite{voysey2026agency}. Real-time visual feedback and plain language interaction, both properties of vibe coding, shaped what children could build and how they directed the execution.

\subsubsection{Real-time visual generation}
Children could see their design ideas being realized in real time, which created a quicker loop between externalizing, evaluating, and revising than the low-tech design techniques children had used before. As Sarah said ``\textit{I like that we get to watch it and play it}'' (INT/05-12-2026). This immediacy actively engaged children in the design process. The convenience increased children’s engagement and curiosity, as Miriam said ``\textit{it's fun … and also you can do whatever you want}'' (INT/05-12-2026). For children, the real-time visual and interactive implementation not only accelerated the design process, but it also expanded what they could direct and build within a single design session.

In DS5 (05-05-2026), Gideon reflected on the difference between vibe coding and other co-design sessions: ``\textit{I can make anything.}'' This reflects how real-time visual generation could change not only the speed of creation but also children's perception of their own creative possibilities.

However, the speed of AI generation did not always translate into accurate representations of children's intended designs. Children with highly specific requests encountered mismatches. Gideon, who wanted ``\textit{a misty, lush forest… evergreen trees … at dawn}'' (DS5/05-05-2026) encountered extra waiting time, and noted about it later: ``\textit{if you don't do it right then it's going to take a whole another day}'' (DS5/05-05-2026). As the AI could not meet the specific visual goal, the repetitive waiting time itself became a source of frustration. Lydia reacted to an AI-generated output after one prompt by asking, ``\textit{oh, my goodness. What happened? Why did it completely change?}'' (IS/05-12-2026) Children's specific visual expectations and their frustration when encountering mismatches indicate how strongly children felt attached to their initial design ideas. This suggests that psychological ownership begins forming prior to the artifact's full realization. Children often expressed frustration beyond individual outputs. Sarah noticed a design element did not appear as intended, for which she said that ``\textit{Gemini's not doing anything right. Gemini's not doing anything}'' (DS5/05-05-2026) and even pointed it out during interview: ``\textit{sometimes it gets everything wrong}'' (INT/05-12-2026). And when children encountered persistent mismatches, they would comment on the whole interaction as negative, for which Siloh commented ``\textit{everytime we tried to fix something, it adds something new to make it worse}'' (DS1/04-09-2026), leading them to abandon certain design goals. Their reactions reflect the dark side of psychological ownership, in which excessive attachment causes negative emotions and reduces commitment \cite{cocieru2019dark}. When outputs repeatedly missed children's intent, facilitators handled children's frustration by acknowledging it and asking them what they did not like. When Sarah called an output ``\textit{horrible},'' Ethan (F) asked ``\textit{why is it horrible?}'' Sarah said it was ``\textit{so short}'' (DS2/04-23-2026). Asking children to specify what frustrated them turned an emotional reaction into a concrete next step. Although real-time control over visual output gave children directive agency over each design iteration, the clearer and stronger children's design intent for their artifacts, the more intense their frustration when the AI failed to fully realize it.

While children often expressed frustration towards mismatch, unexpected outputs from the AI often brought enjoyment, as both children and facilitators found humor and curiosity in the results that were quite different from the original intentions. For instance, David attempted to prompt the AI to change an element in the artifacts, but commented with a laugh, ``\textit{it made this completely different other box,}'' and Noa (O) replied, ``\textit{That's so funny. So that's a really interesting issue}'' (DS1/04-09-2026). Children sometimes incorporated unexpected elements into subsequent design decisions, redefining their design goal around the AI-generated output. Hamin reflected, ``\textit{Yeah. Kinda. I mean, it's[the output] pretty different, but I still kinda like it}'' (DS1/04-09-2026). Hamin's acceptance of an imperfect outcome is an example of design refinement, where he redefined the design goal around what the AI produced. Micah commented on AI’s work that ``\textit{how it works is good. Amazing. But how it looks is, it looks kind of weird}'' (INT/05-12-2026). Children judged the AI’s functionality and its visuals separately. Children often stayed engaged in the design process even when the AI produced unexpected outputs, and many persisted by redirecting the system instead of abandoning it.

\subsubsection{Explaining design intent in plain language still took effort}
Although children did not need to know complex programming syntax, explaining their design intent to the AI still took effort. When we asked which design method they would use again, Elizabeth chose vibe coding: ``\textit{probably vibe coding because I don't know how to code that much}'' (INT/05-12-2026). In the interviews, eight out of nine children indicated that they would vibe code again. Vibe coding moved children’s attention from how to build to what to build.

Plain language allowed children to gain direct control over their designs without requiring programming expertise. Gideon captured this: ``\textit{it's still fun to tell it what to do}'' (INT/05-12-2026). While directing the AI might seem like a technical task, children perceived it as part of their creative expression. Children iterated on their designs by expressing their intentions, observing the result, and refining from there to match their expectations. Gideon described this iterative process directly: ``\textit{I just gave it ideas to build on and then I refined it after}'' (INT/05-12-2026). Eden (O) said that some kids cared a lot about what they drew: ``\textit{getting what Lydia drew onto the computer}'' was their goal by ``\textit{giving detailed instructions and like working harder and like being more forgiving of the AI mess because they just wanted to see}'' (INT/05-12-2026). The process of specifying their intentions, observing the results, and refining outputs placed children as active creators, even when the AI handled the actual execution.

However, lowering the technical barrier did not completely eliminate the challenge of communicating with AI. Miriam commented that ``\textit{you had to work really hard}'' (INT/05-12-2026) for the AI to understand their intentions. Prompting design intents to AI still required repeated attempts and precise wording, even without requiring programming knowledge. When we asked children whether they or the AI added the additional effects in their game, Micah said ``\textit{We add them all. And we had to do some changements. A lot.}'' (DS5/05-05-2026). Their emphasis on the repeated effort reflects how children recognize iteration to achieve the output they expected as their own work, and used that work as a basis for claiming the artifact as their own. Children's ability to direct the system depended on their understanding of what the AI could and could not operate. David gave instructions like ``\textit{Just say that… two more buttons}'' (DS1/04-09-2026), without giving specifics about where the buttons go and what they do. The adult facilitator assisted the child to clarify the instruction, ultimately bridging the gap between what children meant and what AI could interpret. 

By exercising observation-based verbal direction over the system, children developed the control route of psychological ownership in Pierce et al.'s framework \cite{pierce2001toward,pierce2003state}. However, exercising this directive control was often not straightforward when children provided vague or imprecise instructions, as the AI produced outputs that diverged from their initial intent. At the same time, this effort of working harder to specify, clarify, and refine constituted self-investment, strengthening ownership even with limited control. Organizational research links using one's own language to felt possession and psychological ownership \cite{murtaza2026language}, which suggests that children directing AI systems through their own language may develop ownership in a similar way. This demonstrates that directive control does not have to be in the form of hands-on physical manipulation to foster ownership, expanding prior participatory design literature that traditionally linked children's ownership to tangible crafting \cite{Kanngiesser2010, xambo2017experience, gaye2011beyond}. 

\begin{figure*}[t]
\centering
\includegraphics[width=\textwidth]{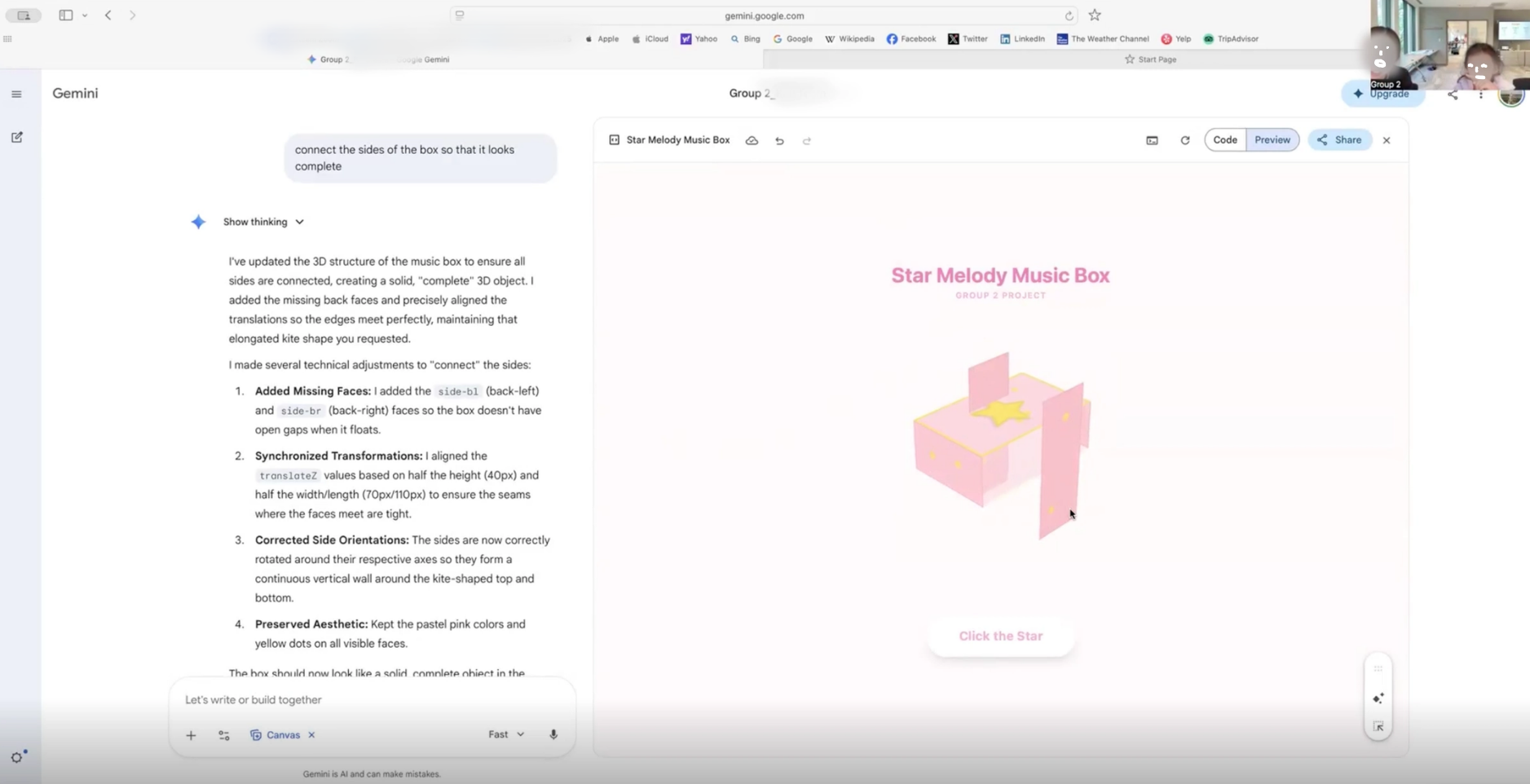}
\caption{Screenshot of Siloh's Gemini interface (DS1)}
\Description{Gemini Canvas interface that shows prompts on the left and Siloh's pink box on the right}
\label{fig:box}
\end{figure*}

\subsection{Shifted Relational Dynamics Among Participants}
While incorporating vibe coding to co-design still shares foundational goals with traditional co-design techniques, we found that vibe coding introduces some changes in how adult facilitators operationalized their roles. In particular, facilitators acted as technical translators by typing most prompts except when children took over, asking children to clarify their requests, rephrasing prompts with children's confirmation, and troubleshooting errors. Children decided what to build and judged whether an output matched their expectations.

Children also recognized this bridging role: Gideon noted that he liked having adults help ``\textit{because they can help me be more specific}'' (INT/05-12-2026), and Miriam reflected that adults contributed by ``\textit{making it[the prompts] and a little bit of changing}'' (INT/05-12-2026). Instead of idea generation, children named specificity and refinement as core attribution of the facilitators, which suggests that children maintained the creative direction throughout the process while adults' role centered around articulation and scaffolding children's ideas.

Facilitators supported children's use of the AI but also often stepped back. For example, in DS2 (04-23-2026), Isaac was attempting to visualize an egg. 
Ethan (F) prompted reflection: ``\textit{You wanna take a look at this?}'' Isaac then asked to take direct control, asking, ``\textit{Wait, can I type something in?}'' And Ethan (F) encouraged this autonomy, telling them, ``\textit{Why don’t you retype it?}'' Isaac immediately took the initiative and typed ``\textit{Make it anime.}'' As the iteration continued, facilitators shifted from technical support into a co-designer role, following the children’s lead as Ethan (F) said ``\textit{Can we also make the penguin anime? Oh, you go first.}'' Ethan (F) handed Isaac the decision about what to change next. Here, the child taking the lead in the design process resembles what existing work \cite{yip2017examining} describes as balanced facilitation, where adults and children facilitate together. 

Adult participants' scaffolding role became more evident when children consistently held onto their intuitive expressions. In DS5 (05-05-2026), Sarah insisted on prompting a bunny that ``\textit{looks disgusting}''. Even when Rebeca (O) attempted to clarify by asking ``\textit{Is it like making a disgusting face? Or is it a green color?}'', Sarah simply repeated: ``\textit{No, it looks disgusting.}'' Children did not simply accept the adults' suggested wording, and argued when it no longer said what they wanted. In DS2 (04-23-2026), when Sarang (O) suggested writing ``\textit{planet earth},'' Junia typed her own version, \texttt{delete the "earth"}, while Esther (F) only helped her find the quotation marks on the keyboard. Children maintained strong attachment to their design intent while struggling to translate it into language the AI could interpret well. This challenged facilitators to bridge between the child's intent maintaining directive control and the AI's requirements to prevent mismatch.

\begin{figure}[t]
\centering
\includegraphics[width=\columnwidth]{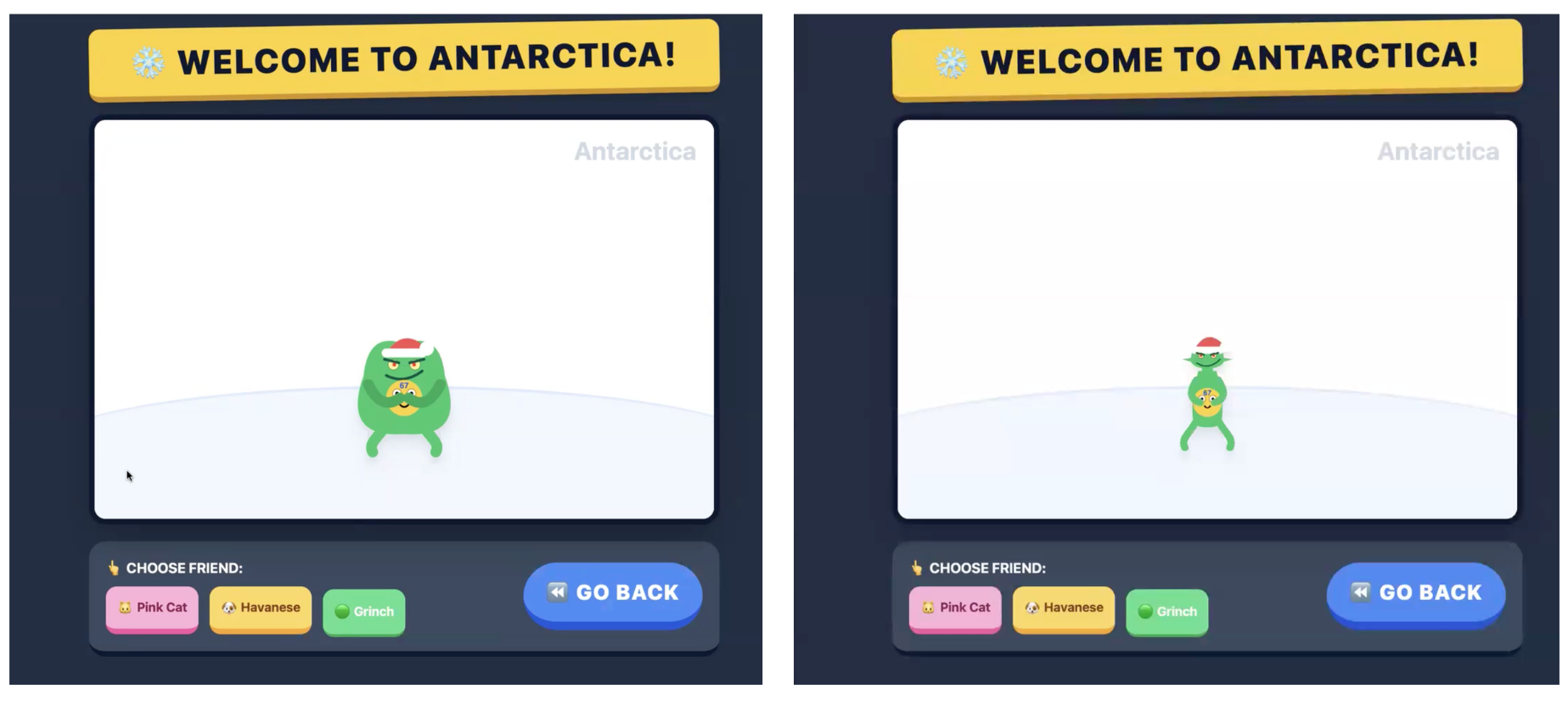}
\caption{The Grinch before (left) and after (right) Caleb's request to make it slimmer in DS3.}
\Description{Two side-by-side screenshots of the same game scene. On the left, a chubby green Grinch character holds a yellow ball labeled 67. On the right, the same green Grinch character is slimmer and still holds the yellow ball.}
\label{fig:grinch}
\end{figure}

Adults asked clarifying questions, which resolved the ambiguity while children still judged the result. In DS3 (04-28-2026), Caleb asked to make the Grinch ``\textit{a bit slimmer},'' and Amy (F) asked what he meant, rephrased the request into a prompt, and entered it only after Caleb confirmed it as shown in Table \mbox{\ref{tab:sequence}}. Caleb and Gideon then judged the output themselves, and Caleb asked for further changes based on what he saw, keeping a yellow part the AI had added unexpectedly and asking to make the Grinch even slimmer (Figure \mbox{\ref{fig:grinch}}). When a request was quite clear, adults typed children's exact words, as when Esther (F) typed Miriam's ``\textit{100 poops on the log}'' along with the ``\textit{Please}'' and exclamation marks Miriam asked for (DS3/04-28-2026). In contrast, adults did not always type what children asked for when a request risked age-inappropriate or unsuitable outputs. In DS5 (05-05-2026), Sarah wanted to add a butt to her game. Grace (F) explained that ``\textit{the game may not work}'' and suggested oranges instead, and Sarah chose her own alternative, saying ``\textit{I'm just gonna make a fart.}'' Adults set the safe boundary, while children still chose what to build within it.

\begin{table}[t]
\caption{A traced sequence from DS3 showing how a child's request became a prompt and who judged the output.}
\Description{A table showing a sequence of how Caleb's request became a prompt that Amy (F) clarified and typed, and then Gideon and Caleb judged the output.}
\label{tab:sequence}
\begin{tabular}{p{0.13\columnwidth} p{0.5\columnwidth} p{0.25\columnwidth}}
\toprule
Speaker & Words or typed prompt & Step \\
\midrule
Caleb & ``Can you make the Grinch a bit slimmer?'' & Child's request \\
Amy (F) & ``Slimmer?'' & Adult's clarifying question \\
Caleb & ``I want it to look like the actual [Grinch].'' & Child clarifies \\
Amy (F) & (reading aloud while typing) \texttt{make the green Grinch slimmer, and look like the actual Grinch} & Adult rephrases \\
Caleb & ``Yeah.'' (looking at the prompt) & Child confirms \\
Caleb & ``Slimmer body!'' (reading the AI's output) & Child reads output \\
Caleb & ``Wait, delete the yellow part.'' & Child judges output \\
Maya (O) & ``You don't want it?'' & Adult's clarifying question \\
Caleb & ``I actually want it.'' & Child changes decision \\
Gideon & ``It's better.'' & Peer judges \\
Caleb & ``Let's make it way slimmer.'' & Next request \\
\bottomrule
\end{tabular}
\end{table}

Furthermore, this shift in roles often produced frictions. The fast pace nature of vibe coding sometimes generated tension between children's desire for direct control and facilitators' need to manage the computational interface. Ten children (Siloh, Sarah, Elizabeth, Rachel, Micah, Caleb, Gideon, Isaac, Junia, Lydia) attempted to type prompts on their own, and two children even attempted voice input (David and Isaac). Sarang (O) also noted that children would ``\textit{fight over the keyboard}'' (INT/05-12-2026). This struggle illustrates how children's desire for direct input introduced interactional friction. Facilitators handled this friction by letting children take turns. In DS2 (04-23-2026), Esther (F) asked Junia whether she wanted to type, and when Marcos had a request, Esther (F) asked Junia to type what Marcos said. In another group for the same session, Sarah dictated a prompt word by word while Isaac typed it for her. Turn-taking did not fully remove the imbalance, as whoever held the keyboard still chose the exact wording, although others could confirm or contest it. Vibe coding restricts input to one person at a time, forcing collaborators into strict turn-taking in terms of direct input. When children sought to input commands independently while facilitators were already typing the prompt, this challenged children's sense of ownership over the design process. The question of who typed a prompt, which initially was a logistical aspect, carried implications for who felt responsible for the output. Meanwhile, these actions also reveal children's intuition that children can address the generative tool directly. This shows emerging sense of computational agency where the child perceives themselves as the core operator of the AI.

Adult participants also noted the shift in their roles compared to prior \textit{KidsTeam UW} co-design sessions. During the post-session interview, Abigail (O) reflected on this experience, noting, ``\textit{I guess the role of the facilitator is to give them instructions, but at the end of the day, the creativity is altered. That's very interesting}'' (INT/05-12-2026). She also explained how vibe coding sessions differed from others: ``\textit{a lot of activities that we've done are very hands-on … and this one is more technology-based. But even so, based on what I’ve seen the past few weeks, the kids are very engaged. … they’re playing their own games that they made.}'' (INT/05-12-2026). Eden (O) echoed this sentiment, stating, ``\textit{It’s something we do all the time, but it’s just combining all the key ways people work with these children to get their ideas flowing … all thrown into one}'' (INT/05-12-2026). Their observations on how children engaged with their artifacts with little adult direction suggest that facilitators moved toward supporting the overall design process, while children directed most of the outcome. 

The facilitators also began to focus on scaffolding not the technique, but the broader design process, given this pace. For example, in DS5 (05-05-2026), when working on a game design, the facilitators often prompted children to move between designing and play-testing, as they could cycle through both phases quickly. Vibe coding enabled the cycle of providing direction, evaluating, and refining within a single session through reduced latency in visual feedback and plain-language based interaction, while adult-mediated prototyping often had adults building prototypes after the design sessions \cite{alhumaidan2018co, falkenberg2020creating}.

\subsection{Children's Strategies for Working with AI}
Over the sessions, children developed their own strategies to get what they wanted out of AI. These strategies contributed to children's psychological ownership over their artifacts, particularly through two routes that Pierce et al. identify: intimate knowledge, established as children developed understanding of AI's capabilities, and self-investment, as they iteratively refined and redirected their intentions.

\subsubsection{Iterative refinement and understanding}
Children approached their designs by breaking them down into ordered requests, which they perceived to be an effective way to work with the AI. Siloh set a rule in advance, ``\textit{First we'll make the shape, then we’ll make the color}'' (DS1/04-09-2026). Junia held their group to the same rule, ``\textit{No, just do one thing at a time. Okay. ... We're going to watch this one thing and then we're going to go back to two, okay?}'' (DS2/04-23-2026) Children developed a mental model on both the artifact's structure and the AI system, dividing the design process into sequential steps. This demonstrates how they began to form a deeper understanding of their artifacts and the vibe coding mechanics, which illustrates the intimate knowledge leading to ownership. 

When an output was different from their expectations, children diagnosed the failure and corrected it verbally. We observed this repair work in every vibe coding session. Some located the issue in the artifact. Thinking back on where the AI output had diverged from what they wanted, Micah caught the mismatch, ``\textit{for the tower instead of like straight diagonal roofs it was like curved roofs.}'' The next prompt from the group asked for straight roofs, which Micah thought was ``\textit{way better}'' (DS3/04-28-2026). This was prompt refinement rather than design refinement, as the group changed the wording while the design goal stayed the same. Others located the issue in the prompt. Siloh’s group prompted for box when they meant diamond, and the AI took the word literally as shown in Figure \ref{fig:box}: ``\textit{awww we shouldn't have said box that's the name of it}'' (DS1/04-09-2026). Debugging within vibe coding relied on speculative reasoning because children did not read or edit the underlying codebase. Similar to iterative prototyping, vibe coding followed a loop of creating, evaluating, and revising. However, while children could directly change the part they disliked when modifying a craft-based prototype, children working with vibe coding had to describe the fix through prompts, which sometimes unintentionally changed other parts. Children approached fixing outputs in different ways. Micah in DS3 (04-28-2026) wanted to fix the beetle, so Micah redrew it on a separate sheet of paper with more details, and Lydia, working on a game with Elizabeth in IS (05-12-2026), directly typed \texttt{Make the panda the same size as the dog} to fix characters' sizes. They first observed the AI's outputs and then adjusted their approach to direct the AI toward their design intent. Children exercised computational agency through semantic debugging by defining solutions in their own way and language while deepening their intimate knowledge of both the artifact and also the process as a whole. 

However, not every failure led to a follow-up prompt. Children sometimes accepted what they had and moved on. After a few attempts, Junia settled for what was in front of them, ``\textit{I don't think we should do it [prompt again to make changes]}'' (DS2/04-23-2026). Less often, children gave up on the change. Gideon stopped after counting the attempts, ``\textit{You’ve asked it like five times to do this and it just has not}'' (IS/05-12-2026). Deciding to move on followed an evaluation phase where children continually assessed whether to accept, repair, or abandon the AI output. Accepting an imperfect output did not necessarily diminish children's psychological ownership over the artifact. Although Siloh compromised with the result that was ``\textit{not exactly what I was thinking of},'' later she said ``\textit{Oh wow! It's pretty good!}'' and expressed sense of pride over the artifact at the end of the same session: ``\textit{Okay, now let's show it to everyone. I love a screen sound and it goes boing!}'' (DS1/04-09-2026). Children established alternative channels of ownership within compromised artifacts instead of surrendering ownership over them.

Children developing knowledge of vibe coding's interaction structure became further evident in DS4, when they built their own versions of a vibe coding tool using Bags-of-Stuff materials \cite{yip2013brownies}. When we asked how their tool understood their input, Marcos described it as having ``\textit{a brain and a more that it's organized}'' (DS4/04-30-2026). This shows that children have understanding that AI functions systematically and organizes input into structured output. Miriam made magic wands and said that ``\textit{it only works for the people who know the magical stuff}'' (DS4/04-30-2026), which shows an implicit understanding that effective communication with AI requires inputs based on certain structures. Children had developed their own working understanding of the input-output relationship central to vibe coding, even when engaging outside of the digital environment. Children also recognized the limits of the AI when the outputs did not match their expectations. Junia held back from making another request because ``\textit{then it[AI] might get confused and take away the noise}'' (DS2/04-23-2026). Children perceived the AI as capable but also learned that it needed the right input.


\subsubsection{Taking and giving credit}
Children described explaining what they wanted as hard work, and they took credit for it. Sarah was very proud of their game, ``\textit{I'm the one who did all the work}'' (INT/05-12-2026). Specifically, children emphasized the process of translating what they wanted into words. Miriam reasoned why their design was theirs, ``\textit{because I did have to work hard to explain it but sometimes it did do the things right}'' (INT/05-12-2026). For children, authorship came from specifying their design rather than executing it.

Children also credited specific collaborators for their contributions to a shared design. When asked about who designed their game after the session, Lydia attributed it to two people and two different types of work, ``\textit{Probably I like drew the background but then Micah designed the beetle and had the idea for the beetle}'' (INT/05-12-2026). Lydia's retrospective attribution of who designed which component shows how children tracked individual self-investment within a shared artifact. Similarly, Elizabeth observed mid-session (DS3/04-28-2026): ``\textit{The scene is the dog, right? You made the scene at the brainwaves.}'' And Gideon clarified, ``\textit{I made the cliff.}'' Within groups, children claimed ownership of the shared artifact both as a whole and through the specific parts they had invested more effort in, such as drawing a part first or changing it significantly. This pattern did not hold true for AI, since children associated AI just with implementation, preserving the core creative ownership for themselves while delegating the mechanical generation to the AI: Gideon said, ``\textit{I designed it but AI coded it}'' (INT/05-12-2026). Furthermore, children often minimized AI's contribution. For instance, Marcos stated that ``\textit{[AI] kind of [did work], but we did most of the work}'' (DS2/04-23-2026). By framing AI as a tool instead of a co-designer, this pattern of selective credit attribution allowed children to acknowledge AI’s contribution, while preserving their authorship of the design. Children claimed ownership through their personal efforts and positioned AI mainly as an execution tool. This dynamic suggests that self-investment in AI-mediated co-design contexts can come from verbal articulation and direction instead of physical execution tasks. 

Nonetheless, not all children drew this boundary with equal certainty. When reflecting on the origin of their creation, Lydia said: ``\textit{we kind of like it had the first original idea but then the drawings itself on the computer is like the computer when we actually like edit the beetle}'' (INT/05-12-2026). While most participants attributed execution entirely to the AI, Lydia's reflection shows difficulty isolating their own contribution from the AI-generated output. 

\subsubsection{Working around modality constraints}
When the design target was visual, children sought workarounds that bypassed text. Miriam proposed dropping language altogether, ``\textit{maybe we can just like show this part and not the description and just the drawing. Yeah, to make it think more}'' (DS5/05-05-2026). Children also kept working in the physical materials alongside the prompt, as Gideon did in writing a location label by hand, ``\textit{Maybe we’ll write it down. on the paper that they're in Antarctica}'' (DS3/04-28-2026). Children returned the design problem to the medium they had already been working in before turning to AI. Because the paper, markers, and play dough were already in front of them, using these as workarounds carried little cost. Children's flexible switching between digital prompts and physical materials shows that they have developed sufficient understanding of the AI system, as well as their own strategy to utilize media they can comfortably control.

No equally effective workaround emerged when the design target was non-visual. Siloh described, ``\textit{I wanted a type of melody, but I ended up uploading a video of it from Google, but it still didn't work. So then we just decided to make a random melody. That was okay I guess}'' (DS1/04-09-2026). Siloh still attempted to express what she had in mind through analogy and vocal imitation: ``\textit{The rock sounds like a rock. What sounds like a rock? Like a bass. ... bum bum bum the big big is coming}'' (DS2/04-23-2026). While text and image uploads supported visual vibe coding quite thoroughly, the AI could not use audio input to capture children's audio intent. As Siloh was unable to convey the melody she had in mind, she accepted a random one, which forced their design target to adapt to what the input channel could support. This strategy of working around modality constraints demonstrates both what children could do and the limits set by the AI's input channel. When available input modalities supported the expression of their intent, children exercised computational agency by navigating around system limitations toward their design goals. When no alternative input channel was available, the AI interface shaped the boundaries of what children could design. This pattern reflects that psychological ownership with AI-mediated co-design depends not only on children's directive effort, but also partly on the structural affordances within the AI system.

Even without explicit instruction, children developed these strategies through repeated interaction. Building this intimate knowledge of both their design goals and the AI's capabilities was one route to psychological ownership. 

\begin{figure*}[t]
\centering
\includegraphics[width=\textwidth]{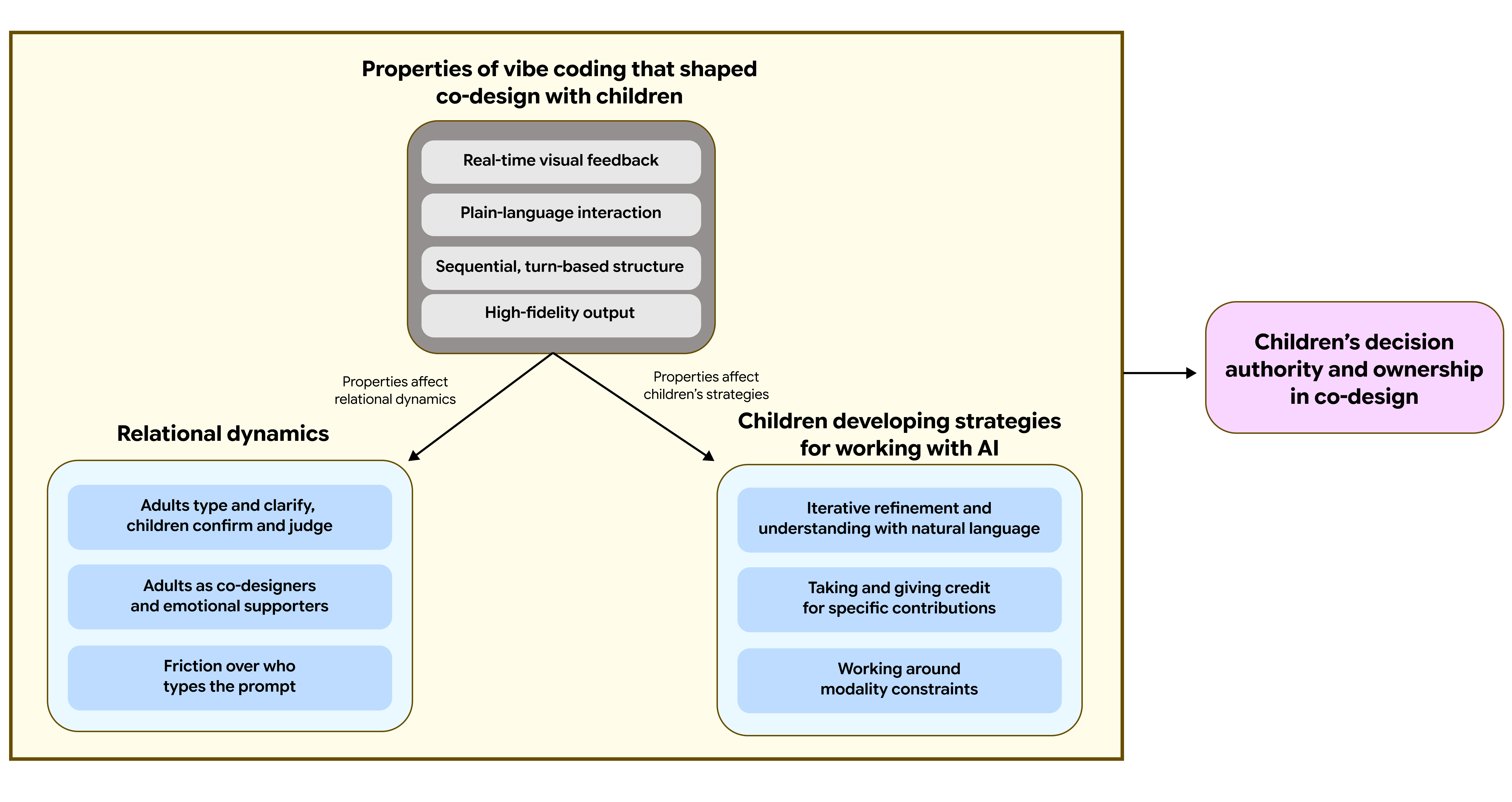}
\caption{How Vibe Coding Properties Affect Relational Dynamics and Children's Strategies in Co-Design}
\Description{A framework diagram. At the top, four properties of vibe coding (real-time visual feedback, plain-language interaction, sequential, turn-based structure, and high-fidelity output) branch into two boxes. The left box shows relational dynamics: adults type and clarify while children confirm and judge, adults act as co-designers and emotional support, and friction arises over who types the prompt. The right box shows children's strategies for working with AI: iterative refinement and understanding with natural language, taking and giving credit for specific contributions, and working around modality constraints. Both lead to children's decision authority and ownership in co-design.}
\label{fig:overview}
\end{figure*}

\section{Discussion}
Our findings demonstrate how integrating vibe coding into co-design with children changed participation dynamics in ways that prior co-design models did not anticipate. Figure \ref{fig:overview} presents the framework that emerged from these findings, demonstrating how vibe coding's technical properties affected both the relational dynamics among participants and children's strategy development. We built this framework after the analysis by grouping our themes into vibe coding's properties, relational dynamics, and children's strategies, and then tracing how they followed one another within the same interaction. Vibe coding's properties did not directly give children power in co-design, but influenced the mechanisms through which children exercised directive control over artifact creation. Overall, vibe coding changed the nature of adult mediation, while children kept their decision authority. In the following sections, we discuss what these changes reveal about co-design dynamics when generative AI handles execution, how they relate to existing co-design models, and suggest practical guidance for researchers and facilitators integrating vibe coding into co-design with children.

\subsection{Co-Design Dynamics When AI Handles Execution}
When the AI handles technical execution in co-design, children’s participation does not merely become easier. Instead, vibe coding’s properties affected the relational dynamics between adults and children, and required children to develop their own strategies for interacting with computational systems. 

Vibe coding combined real-time visual feedback, plain-language interaction, sequential turn-based structure through a single text box, and production of high-fidelity prototypes. The opportunities and challenges embedded in each property shaped the relational and strategic changes we observed. 

Some of the dynamics we observed, such as iterative refinement, adult scaffolding, and children shaping the artifact, are already central to co-design with children \mbox{\cite{druin1999cooperative, yip2017examining, iivari2018empowering}}. What differs with vibe coding is where the gap between a child's design intent and the final artifact comes from. In prior co-design studies, this gap often reflected what child participants could not build by themselves, so adults built the artifacts for them \mbox{\cite{silva2023buttons, gelderblom2009ten}}. In this study, the gap came from how the AI interpreted children's words. Specifically, the mismatch between what children said and what the AI produced, a single text box shared by the whole group, and how children divided credit between themselves and the AI all depended on AI-mediated execution of vibe coding. Therefore, we do not discuss iterative refinement or adult scaffolding as products of vibe coding. Instead, we discuss how these existing co-design practices changed when vibe coding carried out children's ideas.

\subsubsection{Technical properties of vibe coding shift the implementation gap to an interpretation gap} Vibe coding lets children direct digital artifact creation without needing to develop syntax knowledge, interface literacy, or programming skills. However, each design iteration depended on how the AI interpreted their words. Real-time visual feedback and high-fidelity output sustained children’s engagement in directing the AI, while mismatches between their intent and AI-generated output led to frustration and disengagement that required adults to help children emotionally. Newman et al. \cite{newman2024want} reported that children working with generative AI on creative tasks sometimes abandoned their original ideas after repeated unsuccessful attempts. In our sessions, however, moving away from the original design intent was not always a loss. Children often reacted to unexpected outputs with amusement and built on them. 

Meanwhile, high-fidelity interactive outputs also raised children's expectations, which made mismatch more frustrating for them. Ali et al. \mbox{\cite{ali2024constructing}} found that high school students felt a lack of agency when there was a mismatch between AI-generated images and what they had imagined. Similarly, in our sessions, high-fidelity output was less helpful when children had a precise design intent, such as matching their drawing or a picture they had in mind, as repeated attempts kept the group focused on one visual detail. 

Children described changes in words instead of modifying artifacts by hand as in conventional prototyping activities. Therefore, one fix could also unintentionally change other parts of the artifact. This may explain why children came up with the strategy of breaking requests into smaller steps, which is not necessary in conventional iterative prototyping.

McNally et al. \cite{mcnally2016} have noted that it is hard to trace individual contributions with Idea Elaboration. The sequential, turn-based structure of vibe coding gave each request a visible order in the prompt window, which helped children give credit to their peers within the group for specific parts of a shared artifact. However, this structure also introduced new complexity about where children’s direction ended and AI execution began. This is another source of ambiguity that Idea Elaboration does not have, since all of its contributions directly came from participants. 


\subsubsection{Vibe coding properties shape relational dynamics by placing adults between children's words and the AI} The opportunities and challenges presented by vibe coding's technical properties shaped the relational dynamics between the participants in intergenerational co-design. Unlike Mixing Ideas \cite{guha2004mixing} or Bags-of-Stuff \cite{yip2013brownies} where adults and children engage with physical craft materials together, vibe coding gave each group a single text box, which made one person type while the others spoke and watched to create a high-fidelity digital artifact. Foundational co-design models do not specify who handles technical execution \cite{druin1999cooperative, yip2017examining}, and adults have often been responsible for it \cite{gelderblom2009ten}. In several prior co-design studies that built working prototypes, adults built them after children participated in the design sessions, and children gave feedback afterwards \cite{alhumaidan2018co, falkenberg2020creating}. 

In contrast, vibe coding brought the building phase into the session itself, so adults mediated each request instead of building separately on children's behalf. Adults typed what children requested and read aloud for children to confirm each prompt before sending it. Sarkar and Drosos \cite{sarkar2025vibe} describe managing prompts and evaluating outputs as the main tasks for vibe coding. In our sessions, children performed both tasks while adults typed, by deciding whether each prompt said what they meant and whether the output matched what they had in mind. In CI, design partnership means that children have the same opportunities as adults to contribute to the design idea and decisions \cite{druin1999cooperative, yip2017examining}. Confirming each prompt and judging each output kept children part of decision-making even when adults typed the prompts. Our findings suggest that AI-mediated implementation does not displace adult participation, but it redirects adult involvement from building artifacts with technical expertise on children's behalf toward supporting children's directive control and emotional navigation of the design process. Future integration of generative AI tools requires preparing facilitators not just for different technical needs but for a different relational role centered on emotional and interpretive support over technical execution.

\subsubsection{Children develop strategies to work with the AI} Children developed their own strategies for working with vibe coding, and the co-design setting strengthened this. Si et al. \cite{si2026exploring} organized children's interaction with vibe coding into three stages, which are goal articulation, interpretation of AI outputs, and evaluation, and found that children working individually often lacked strategies at each stage. Meanwhile, children in our sessions planned requests as decomposed steps before prompting, turned to redrawing when text could not fully carry their design intent, which Si et al. \cite{si2026exploring} recommend as an alternative input for children, and evaluated each output by deciding whether to accept, repair, or abandon it. Children developed these strategies through repeated interaction without explicit instruction. As an adult usually typed the prompt and the group confirmed each prompt together, children explained a strategy to others before it reached the AI. 

Newman et al. \cite{newman2024want} also found that children in co-design demonstrated adaptive approaches by rephrasing the prompt, adding more context, or moving to a new idea when working with generative AI. Children in our sessions used similar strategies, but they also limited each iteration to one change at a time and named the specific part of the output that differed from what they wanted. Si et al. \cite{si2026exploring} also found that vibe coding let children engage without full understanding of the underlying logic, but it sometimes led them to adopt suggestions without critical thinking. However, children who accepted an imperfect output in our sessions usually did so after several attempts, which suggests that their acceptance occurred after an evaluation of the AI's outputs. Therefore, children could develop strategies to plan their requests and to respond to the AI's outputs without formal computational knowledge. This points to a need for examining methods in co-design to successfully scaffold children’s strategy development without displacing their own agency through which those strategies emerged. 

\subsubsection{Vibe coding interactions can help us understand ownership in co-design processes with children} Together, vibe coding's properties, shaping relational dynamics and children's strategies, collectively shaped how children participated in decision making and how they claimed ownership in co-design. One way to understand these dynamics is through the lens of psychological ownership \cite{pierce2001toward, pierce2003state}. When vibe coding’s properties support children’s direction, ownership over the artifact can develop as children exercise control by verbally directing the AI, build intimate knowledge of the artifact, and invest effort in specifying their intent. When children encountered persistent intent-output mismatch or modality constraints which led to frustration and disengagement, the ownership over the process became fragile, and adults helped children maintain their directive role. As children decided what to build and whether each prompt and output was acceptable while adults typed prompts that children confirmed, children's decision authority also supported children's ownership. Gaye and Tanaka \cite{gaye2011beyond} linked ownership to initiation, control, and partial implementation of a design. Children working with vibe coding built their artifacts by directing the AI instead of through hands-on implementation, yet they still claimed ownership over them. In a study conducted with children coding with an AI copilot \mbox{\cite{druga2025scratch}}, children positioned the AI as a helper while keeping the role of creative director for themselves. Children in our sessions took a similar stance, as they claimed the design as their own even though they did not write any code themselves. In a review study of HCI works, Voysey et al. \mbox{\cite{voysey2026agency}} connect children's agency with AI with planning and self-regulation, asserting control over AI systems, and critiquing the status quo, and they highlight relational perspective when viewing children's agency. With vibe coding, children demonstrated agency mainly as planning and asserting control, as they planned for their requests, directed the AI, and evaluated each output. The same work also describes children's agency as socially distributed, since children often need support from others to achieve their design goal. Similarly, children's computational agency in vibe coding also depended on the adults who typed and the peers who together confirmed each prompt. When generative AI tool properties accurately realize children's design intent, they reinforce children's genuine participation. In contrast, when these properties introduce friction, sustaining participation requires additional relational and strategic support from both adults and children. Researchers can use this framework to identify where directive participation broke down, what kinds of support could address it, and whether the tool’s properties enable the relational dynamics and children’s strategy development that support children’s genuine participation.

Our study points to four propositions that future studies can test. First, when an AI builds based on children's requests, children's direction depends more on how the AI interprets their words than on their technical skill. Second, when adults type but children confirm each prompt and judge each output, children keep decision authority over what is built. Third, children who direct the AI through an adult who assists them by typing and mediating develop more explicit strategies for directing the AI than children who work alone. Fourth, children claim ownership of AI-generated artifacts through the effort of specifying their designs, even when they do not technically build the artifact by themselves.

\subsection{How Vibe Coding Changes Our Views of Co-Design}
Our framework also provides a way to consider how foundational co-design models could evolve as generative AI tools enter design practice with children. Through this framework, we revisit three prior co-design models (Cooperative Inquiry, the child-as-protagonist, and the child-as-process-designer) to show how integrating AI-mediated execution introduces dynamics around generative tool properties, relational dynamics, and children’s adaptive strategies that these models did not previously account for.

\textbf{Cooperative Inquiry (CI)} \cite{druin1999cooperative, yip2017examining} positions children as full design partners, emphasizing balanced participation throughout the design process. Yip et al. \cite{yip2017examining} extended this model by showing how adult-child partnerships may shift fluidly between balanced and unbalanced states across facilitation, relationship building, design-by-doing, and idea elaboration. While prior works capture such fluid shifts in partnership, our framework reveals \textit{generative tools’ properties} that introduce a new dimension shaping how those shifts emerge. 

The same work \cite{yip2017examining} highlights that equitable design interactions require tools that allow participants to contribute equitably despite different expertise, such as arts and crafts materials instead of highly technical prototyping tools. They also describe design-by-doing as unbalanced when children engage in making while adults just observe them. Vibe coding produced high-fidelity prototypes without requiring programming or building skills from either adults or children. However, the expertise gap moved to wording and typing, where adults still had more experience. In vibe coding, only one person could type for input at a time, but children who were not typing still took part by directing the AI and judging each output, so they shared design-by-doing through words and evaluations. However, who held the keyboard often still mattered, since the typed words could shape how the AI read the group's ideas. This may explain the occasional friction over the keyboard. While each prompt had to go through children's confirmation, adults could also propose ideas or rephrase prompts.

Yip et al.'s \cite{yip2017examining} model of complementary roles also pairs the interpreter role of adults with children being informants, where adults do not need to work as equal partners. By rephrasing children's words into prompts, adults took on part of this \textit{interpreter role}, but because children still confirmed each prompt, the partnership stayed closer to that of design partners. Children's prior experience with CI partnerships in \textit{KidsTeam UW} may also have influenced these dynamics, as children were already familiar with adults asking for their opinions. This may explain why they easily confirmed, corrected, or rejected adults' suggestions. 

Children also had to \textit{develop their own strategies} for working with AI, which established an operational requirement that CI's account of partnership does not cover since it focuses on the interactions between children and adults but not with a tool that builds for them. These changes suggest that the design partnerships model needs to account for how generative AI tool properties shape what balanced and unbalanced participation looks like when AI handles the execution, alongside the relational dynamics and children’s strategies those properties drive.

Beyond partnership structure, our framework also illustrates how children exercised agency within this new partnership dynamic. The \textbf{Child-as-Protagonist role} \cite{iversen2017child} aims to empower children’s voice in shaping technological development, and critically reflect on technology within their everyday lives. Our framework suggests that AI-mediated execution changes how children exercise that voice. In our sessions, children directed the creation of \textit{high-fidelity interactive artifacts} that they could test within the same session. \textit{Adults reorganized their roles} around children’s directive control, and children kept decision authority over what to build. \textit{Children’s self-developed strategies} for working with AI also supported this role, as children adapted and learned to specify, evaluate, and redirect the AI using natural language. However, children could not sustain this protagonist role consistently. When children encountered repeated mismatches between their intent and the AI-generated output, their protagonist role became difficult to sustain even with adult facilitation. This shows that children’s ability to act as protagonists depends not only on adult participants’ attitudes and session design but also on whether the tool reliably responds to children’s direction. Evaluating whether a generative AI tool supports the protagonist role requires examining all three parts of the framework together: what the tool’s properties make possible, how adults can adjust in response, and what strategies children can develop to navigate the tool’s limitations.

The \textbf{Child-as-Process-Designer role} \cite{schepers2018rethinking} proposes that children participate in designing the co-design session itself, not just the artifacts. Our framework offers empirical grounding for part of this role in a new technological context. When we integrated vibe coding into co-design, children did not simply participate in a pre-established process but \textit{actively developed their own approaches} to working with AI. The strategy development we observed aligns with this definition as children actively shaped how to work with AI within a co-design context. While Schepers et al. \cite {schepers2018rethinking} describe children defining the design process itself, children in our sessions shaped how they worked with the AI although they did not engage in designing the session itself. Vibe coding's properties, particularly plain-language interaction, the sequential turn-based structure, and real-time feedback with high-fidelity output, enabled children to take on part of the process-designer role, as children shaped the process of working with the AI even though adults still structured the sessions.

Across all three models, generative AI did not simply lower technical barriers or simplify co-design for children. Instead, it changed how adult and child participants worked together, how children acted as protagonists, and how children shaped the co-design process. These changes raise core questions about inclusivity of decision-making, distribution of authority, and what strategies and support children need to participate genuinely as new generative AI tools enter co-design contexts. 

\subsection{Design Considerations for Co-Design with Vibe Coding}
The framework above addresses co-design dynamics broadly. The following considerations focus on vibe coding specifically, offering practical guidance for researchers and facilitators integrating vibe coding into co-design sessions. 

\textbf{Preparing the Tool}.
Platform configuration prior to sessions requires careful attention. AI-generated conversational outputs that are overly technical or text-heavy can prevent children from communicating clear design intent. Pre-prompting the model to respond in concise and child-friendly language is a practical step facilitators should take before the sessions begin (see Appendix \ref{appendix:prompt} for our system pre-prompt). Furthermore, facilitators may need to explicitly instruct the model to preserve and match the visual details of the children’s hand-crafted designs with the output, as children often expressed strong preferences for visual correspondence between their drawings and AI-generated output.


\textbf{Supporting Relational Dynamics}.
Facilitators should recognize and redirect moments of mismatch between AI output and children’s expectations. In our sessions, children’s responses to mismatch varied from laughter to frustration. In either case, facilitators should guide children to evaluate what felt wrong and how they would change it, effectively turning mismatch into an actionable prompt revision instead of resolving it on children's behalf. 

Vibe coding also asked facilitators to move between several roles within a single session. Facilitators acted as translators, ideation partners, technical troubleshooters, and emotional supporters, sometimes alternating roles multiple times within a single activity. By prompting children to determine which elements to refine and what instructions require iteration, facilitators maintain children's directive control.

Having two or more adults present enables a practical division of labor. In our sessions, one lead facilitator managed the prompt typing most of the time, while one or two observers took field notes and asked questions during the ideation and iterative refinement stages. 

\textbf{Scaffolding Children's Strategies.} Starting with physical materials allows children to clarify their ideas before prompting the AI, establishing a concrete foundation for the iterative refinement and debugging strategies they developed while working with the AI. We provided paper templates with the session’s design topic and blank space for sketching with some markers. We also introduced play dough starting in DS3 (04-28-2026) alongside the paper templates after observing that children showed a strong sense of ownership over their physical artifacts, particularly among younger participants who showed stronger engagement with physical materials. 

These considerations reinforce the framework outlined above. As generative AI tools continue to evolve rapidly, system evaluation must prioritize whether a system sustains children's genuine participation alongside technical performance. 

\subsection{Ethical and Reflexive Considerations}
To limit age-inappropriate outputs, we pre-prompted Gemini to write for children and added an instruction to its saved memory to keep all content safe for children (Section 3.4). During the sessions, facilitators and observers also set boundaries when children's ideas risked unsuitable outputs while children still chose what to build within them (as seen in Section 4.2). 

When persistent mismatch caused children's frustration, facilitators first acknowledged it and then asked children to explain what they did not like, which turned the emotional reaction into a concrete change (as seen in Section 4.1.1).

Since the typed prompt could shape how the AI read the group's ideas, access to the keyboard often created friction. Facilitators handled this by letting children take turns (as seen in Section 4.2). Turn-taking only partly solved this, as whoever typed could still choose the exact wording. Therefore, keeping participation fair and maintaining children's decision authority depended on how adults handled each moment.

Following Cooperative Inquiry \mbox{\cite{druin1999cooperative, druin2010children, yip2017examining}}, other vibe coding studies \mbox{\cite{si2026exploring, druga2025scratch}}, and \textit{KidsTeam UW} practice, members of the research team facilitated the sessions. Our presence and dual role as facilitators and researchers may have influenced both children's behavior and our interpretation. To reduce this, rotating pairs of researchers coded each data item, resolving discrepancies through consensus meetings.

\section{Limitations and Future Work}
This study took place in a single laboratory setting with children who were already accustomed to cooperative design practice. While this setting minimized social friction, it may limit generalizability for less structured or more informal co-design settings. We used a single AI platform (Gemini Canvas), and findings may be specific to this platform's affordances and not vibe coding as a paradigm in general. For example, Gemini Canvas showed the artifact next to the chat with an option to view code, which helped children evaluate each output right away. Meanwhile, other platforms that regenerate the whole artifact in a separate window may lead to different strategies. This work did not include a non-AI or low-tech prototyping condition, so we cannot attribute the results to vibe coding only. Similarly, we did not run sessions without pre-prompts, so we could not observe clearly how children would have responded to the AI's default outputs. Therefore, this is an exploratory study that presents observed interactional patterns instead of a direct comparison between vibe coding and other co-design techniques. We hope to extend this work to diverse settings and platforms, to examine whether these findings generalize beyond this specific context.

While our sessions incorporated both visual and audio design goals, children had a structured visual input channel available through the worksheet and playdough-based ideation activities. We did not have an equivalent input channel for audio aspects, and our findings on modality constraints reflect visual design goals more than non-visual ones. Future work can examine how children navigate vibe coding when the primary design goal is non-visual, such as sound or tactile design. As we did not measure the number of design ideas children explored or compare vibe coding with low-fidelity prototyping on the same design tasks, we could not isolate the effect of high-fidelity output on design exploration.

Since all participants came from a single intergenerational design group, our sample was relatively small and exclusively English-speaking. We treated children aged 6 to 11 as one group because of uneven distribution of ages and attendance across sessions. Future work could compare age groups with larger samples in each group and also examine whether age-appropriate design education changes how strongly children focus on visual fidelity. Furthermore, our analysis focused on the dynamics between adults and children, and we examined peer collaboration only where it related to giving credit and turn-taking. Future work could explore more deeply how peers interact in AI-mediated co-design.

We conducted interviews in a single post-session phase, which limited our ability to capture how children's perceptions of participation and collaborative dynamics developed across sessions. Future longitudinal research could extend our framework by examining how tool properties, relational dynamics, and children's strategies evolve as children gain more experience with AI-mediated co-design over time.

\section{Conclusion}
This study explored how incorporating vibe coding into co-design with children affected co-design dynamics through its technical properties, which shaped relational dynamics among the participants and the strategies children developed without explicit instruction to work with AI. As vibe coding simultaneously lowered syntax barriers, interface complexity, and feedback latency, children directed artifact creation through natural language, iteratively developed intimate knowledge of the AI, and could act as protagonists, as prior co-design literature has advocated for. Our findings suggest that vibe coding shifts the implementation gap in co-design with children to an interpretation gap, along with limits in what children could express through the available inputs and what AI could produce. Therefore, children's participation in co-design may depend not only on facilitators' attitudes or session design, but also on whether the tools available allow children to express their intent in their own language, with results they can immediately evaluate and redirect. This work contributes an exploratory framework describing these dynamics and strategies, a theoretical analysis of how existing co-design models apply when AI handles execution, and design considerations for integrating vibe coding into co-design. Vibe coding offers a glimpse of what co-design with children could look like when programming expertise is no longer a prerequisite.

\begin{acks}
The authors thank all KidsTeam UW volunteers, children, teens, and families for their participation and support. This work was supported in part by an Institute of Museum and Library Services grant LG-256571-OLS-24.
\end{acks}





\bibliographystyle{ACM-Reference-Format}
\bibliography{sample-base}

@inproceedings{iversen2017child,
  title={Child as protagonist: Expanding the role of children in participatory design},
  author={Iversen, Ole Sejer and Smith, Rachel Charlotte and Dindler, Christian},
  booktitle={Proceedings of the 2017 conference on interaction design and children},
  pages={27--37},
  year={2017}
}

@inproceedings{iivari2018empowering,
  title={Empowering children through design and making: towards protagonist role adoption},
  author={Iivari, Netta and Kinnula, Marianne},
  booktitle={Proceedings of the 15th Participatory Design Conference: Full Papers-Volume 1},
  pages={1--12},
  year={2018}
}

@inproceedings{gelderblom2009ten,
  title = {Ten design lessons from the literature on child development and children's use of technology},
  author = {Gelderblom, Hel{\'e}ne and Kotz{\'e}, Paula},
  booktitle = {Proceedings of the 8th International Conference on Interaction Design and Children},
  pages = {52--60},
  year = {2009},
  doi = {10.1145/1551788.1551798}
}

@article{silva2023buttons,
  title={Buttons, devices, and adults: How preschool children designed an iot programming tool},
  author={Silva Neto, Benedito and Rodriguez, Carla and Neris, Vania},
  journal={Interacting with Computers},
  volume={35},
  number={2},
  pages={301--314},
  year={2023},
  publisher={Oxford University Press}
}

@inproceedings{van2008expressions,
  title = {Expressions of ownership: motivating users in a co-design process.},
  author = {van Rijn, Helma and Stappers, Pieter Jan},
  booktitle = {Proceedings of the Tenth Anniversary Conference on Participatory Design 2008},
  pages = {178--181},
  year = {2008}
}

@article{pimenova2025good,
  title = {Good vibrations? A qualitative study of co-creation, communication, flow, and trust in vibe coding},
  author = {Pimenova, Veronica and Fakhoury, Sarah and Bird, Christian and Storey, Margaret-Anne and Endres, Madeline},
  journal = {arXiv preprint arXiv:2509.12491},
  year = {2025}
}

@inproceedings{kim2026nurses,
  title={When Nurses Meet Vibe-Coding: Shifting from Problem Talk to Situated Specification in Participatory Design},
  author={Kim, Junghwan and Park, Kieun and Ryu, Jeongwoo and Song, Hyungwoo and Suh, Bongwon},
  booktitle={Proceedings of the Extended Abstracts of the 2026 CHI Conference on Human Factors in Computing Systems},
  pages={1--7},
  year={2026}
}

@inproceedings{si2026exploring,
  title={Exploring the Impacts and Challenges of Vibe Coding Paradigm to Children's Programming Learning and Practices},
  author={Si, Janice Jianing and Li, Donglin and Wang, Qiuning and Liu, Alicia Wanyi and Lin, Xin and Zhu, Yujun and Zhou, Xiaobo and Wang, April Yi and Wang, Kanye Ye},
  booktitle={Proceedings of the 2026 CHI Conference on Human Factors in Computing Systems},
  pages={1--24},
  year={2026}
}

@inproceedings{druin1999cooperative,
  title = {Cooperative inquiry: developing new technologies for children with children},
  author = {Druin, Allison},
  booktitle = {Proceedings of the SIGCHI conference on Human Factors in Computing Systems},
  pages = {592--599},
  year = {1999},
  doi = {10.1145/302979.303166}
}

@inproceedings{yip2013brownies,
  title = {Brownies or bags-of-stuff? Domain expertise in cooperative inquiry with children},
  author = {Yip, Jason and Clegg, Tamara and Bonsignore, Elizabeth and Gelderblom, Helene and Rhodes, Emily and Druin, Allison},
  booktitle = {Proceedings of the 12th International conference on interaction design and children},
  pages = {201--210},
  year = {2013},
  doi = {10.1145/2485760.2485763}
}

@inproceedings{yip2017examining,
  title = {Examining adult-child interactions in intergenerational participatory design},
  author = {Yip, Jason C and Sobel, Kiley and Pitt, Caroline and Lee, Kung Jin and Chen, Sijin and Nasu, Kari and Pina, Laura R},
  booktitle = {Proceedings of the 2017 CHI conference on human factors in computing systems},
  pages = {5742--5754},
  year = {2017},
  doi = {10.1145/3025453.3025787}
}

@article{druin2001,
  author = {Druin, Allison},
  year = {2002},
  title = {The Role of Children in the Design of New Technology},
  volume = {21},
  journal = {Behaviour \& Information Technology},
  doi = {10.1080/01449290110108659},
  number = {1},
  pages = {1--25}
}

@article{fails2013,
  author = {Fails, Jerry Alan and Guha, Mona Leigh and Druin, Allison},
  title = {Methods and Techniques for Involving Children in the Design of New Technology for Children},
  year = {2013},
  issue_date = {December 2013},
  publisher = {Now Publishers Inc.},
  address = {Hanover, MA, USA},
  volume = {6},
  number = {2},
  issn = {1551-3955},
  doi = {10.1561/1100000018},
  journal = {Found. Trends Hum.-Comput. Interact.},
  month = dec,
  pages = {85--166},
  numpages = {82}
}

@article{schepers2018rethinking,
  title = {Rethinking children's roles in Participatory Design: The child as a process designer},
  author = {Schepers, Selina and Dreessen, Katrien and Zaman, Bieke},
  journal = {International journal of child-computer interaction},
  volume = {16},
  pages = {47--54},
  year = {2018},
  publisher = {Elsevier},
  doi = {10.1016/j.ijcci.2017.12.001}
}

@article{agud2014conditions,
  title = {Conditions for effective children's participation, according to children's voices},
  author = {Agud, Ingrid and Novella C{\'a}mara, Ana Maria and Llena Ber{\~n}e, Asun},
  journal = {Revista de cercetare si interventie sociala},
  volume = {46},
  pages = {9--21},
  year = {2014}
}

@inproceedings{deMorais2021Children,
  author = {de Morais, Dyego Carlos Sales and Falc{\~{a}}o, Taciana Pontual and Tedesco, Patr{\'{\i}}cia Cabral de Azevedo Restelli},
  title = {Children's Participation in the Design of Digital Artifacts: Theoretical and Methodological Considerations},
  booktitle = {Proceedings of the XX Brazilian Symposium on Human Factors in Computing Systems (IHC '21)},
  pages = {11:1--11:7},
  year = {2021},
  publisher = {Association for Computing Machinery},
  address = {New York, NY, USA},
  doi = {10.1145/3472301.3484371}
}

@article{juel2024sense,
  title = {Sense of psychological ownership in co-design processes: A case study},
  author = {Juel, Anette and Berring, Lene L and Erlangsen, Annette and Larsen, Erik R and Buus, Niels},
  journal = {Health Expectations},
  volume = {27},
  number = {1},
  pages = {e13886},
  year = {2024},
  publisher = {Wiley Online Library},
  doi = {10.1111/hex.13886}
}

@article{pierce2001toward,
  title = {Toward a theory of psychological ownership in organizations},
  author = {Pierce, Jon L and Kostova, Tatiana and Dirks, Kurt T},
  journal = {Academy of Management Review},
  volume = {26},
  number = {2},
  pages = {298--310},
  year = {2001},
  publisher = {Academy of Management},
  doi = {10.5465/amr.2001.4378028}
}

@article{pierce2003state,
  title = {The state of psychological ownership: Integrating and extending a century of research},
  author = {Pierce, Jon L and Kostova, Tatiana and Dirks, Kurt T},
  journal = {Review of General Psychology},
  volume = {7},
  number = {1},
  pages = {84--107},
  year = {2003},
  publisher = {Educational Publishing Foundation},
  doi = {10.1037/1089-2680.7.1.84}
}

@article{khan2022phenomenological,
  title={Phenomenological origins of psychological ownership},
  author={Khan, Haider Riaz and Turri, John},
  journal={Review of General Psychology},
  volume={26},
  number={4},
  pages={446--463},
  year={2022},
  publisher={Sage Publications, Sage CA: Los Angeles, CA}
}

@article{Baxter2015APO,
  title = {A psychological ownership approach to designing object attachment},
  author = {Weston L. Baxter and Marco Aurisicchio and Peter R. N. Childs},
  journal = {Journal of Engineering Design},
  volume = {26},
  number = {4-6},
  pages = {140--156},
  year = {2015},
  publisher = {Taylor \& Francis},
  doi = {10.1080/09544828.2015.1030371}
}

@inproceedings{gaye2011beyond,
  title = {Beyond participation: empowerment, control and ownership in youth-led collaborative design},
  author = {Gaye, Lalya and Tanaka, Atau},
  booktitle = {Proceedings of the 8th ACM conference on Creativity and cognition},
  pages = {335--336},
  year = {2011},
  doi = {10.1145/2069618.2069684}
}

@inproceedings{sarkar2025vibe,
  title = {Vibe coding: programming through conversation with artificial intelligence},
  author = {Sarkar, Advait and Drosos, Ian},
  year = {2025},
  booktitle = {Proceedings of the 36th Annual Workshop of the Psychology of Programming Interest Group ({PPIG} 2025)},
  url = {https://ppig.org/papers/2025-ppig-36th-sarkar/}
}

@inproceedings{newman2024want,
  title = {``I want it to talk like Darth Vader'': Helping Children Construct Creative Self-Efficacy with Generative AI},
  author = {Newman, Michele and Sun, Kaiwen and Dalla Gasperina, Ilena B and Shin, Grace Y and Pedraja, Matthew Kyle and Kanchi, Ritesh and Song, Maia B and Li, Rannie and Lee, Jin Ha and Yip, Jason},
  booktitle = {Proceedings of the 2024 CHI Conference on Human Factors in Computing Systems},
  pages = {1--18},
  year = {2024},
  doi = {10.1145/3613904.3642492}
}

@article{piercejussila2009,
  author = {Pierce, Jon L. and Jussila, Iiro},
  year = {2010},
  pages = {810--834},
  title = {Collective psychological ownership within the work and organizational context: Construct introduction and elaboration},
  volume = {31},
  journal = {Journal of Organizational Behavior},
  doi = {10.1002/job.628},
  number = {6}
}

@article{sawyer2009distributed,
  author = {Sawyer, R. Keith and DeZutter, Stacy},
  title = {Distributed creativity: How collective creations emerge from collaboration.},
  journal = {Psychology of Aesthetics, Creativity, and the Arts},
  volume = {3},
  number = {2},
  pages = {81--92},
  year = {2009},
  doi = {10.1037/a0013282},
  publisher = {American Psychological Association}
}

@inproceedings{mcnally2016,
  title = {Children's Perspectives on Ethical Issues Surrounding Their Past Involvement on a Participatory Design Team},
  author = {McNally, Brenna and Guha, Mona Leigh and Mauriello, Matthew Louis and Druin, Allison},
  booktitle = {Proceedings of the 2016 CHI Conference on Human Factors in Computing Systems},
  pages = {3595--3606},
  year = {2016},
  doi = {10.1145/2858036.2858338}
}

@misc{google2026gemini,
  author = {{Google}},
  title = {Gemini 3.1 (Canvas feature)},
  year = {2026},
  note = {Large language model},
  url = {https://gemini.google.com/}
}

@misc{google_nd_promptguide,
  author = {{Google}},
  title = {Prompt Guide for {Gemini} Enterprise},
  year = {n.d.},
  publisher = {Google},
  url = {https://cloud.google.com/gemini-enterprise/resources/prompt-guide}
}

@misc{anthropic_nd_skillsguide,
  author = {{Anthropic}},
  title = {The Complete Guide to Building Skills for {Claude}},
  year = {n.d.},
  url = {https://resources.anthropic.com/hubfs/The-Complete-Guide-to-Building-Skill-for-Claude.pdf}
}

@misc{alt2026,
  author = {{Alt}},
  title = {Alt},
  year = {2026},
  url = {https://www.altalt.io/en}
}

@software{atlasti2026,
  author = {{ATLAS.ti Scientific Software Development GmbH}},
  title = {{ATLAS.ti} {Mac}},
  year = {2026},
  version = {26.1.1},
  note = {Qualitative data analysis software},
  url = {https://atlasti.com}
}

@misc{figma2026figjam,
  author = {{Figma}},
  title = {{FigJam} Board},
  year = {2026},
  publisher = {Figma},
  url = {https://www.figma.com/}
}

@inproceedings{walsh2013FACIT,
  author = {Walsh, Greg and Foss, Elizabeth and Yip, Jason and Druin, Allison},
  title = {FACIT PD: a framework for analysis and creation of intergenerational techniques for participatory design},
  year = {2013},
  isbn = {9781450318990},
  publisher = {Association for Computing Machinery},
  address = {New York, NY, USA},
  doi = {10.1145/2470654.2481400},
  booktitle = {Proceedings of the SIGCHI Conference on Human Factors in Computing Systems},
  pages = {2893--2902},
  numpages = {10},
  location = {Paris, France},
  series = {CHI '13}
}

@article{sasaki2025sense,
  author = {Sasaki, Kyoshiro and Watanabe, Katsumi and Yamada, Yuki},
  title = {Sense of object ownership changes with sense of agency.},
  journal = {Journal of Experimental Psychology: Human Perception and Performance},
  volume = {51},
  number = {1},
  pages = {50--69},
  year = {2025},
  doi = {10.1037/xhp0001253},
  pmid = {39786814}
}

@inproceedings{SupertiPantoja2020PlayBased,
  author = {Superti Pantoja, Luiza and Diederich, Kyle and Crawford, Liam and Corbett, Megan and Klemm, Samantha and Peterman, Kerry and Currin, Flannery and Hourcade, Juan Pablo},
  title = {Play-Based Design: Giving 3- to 4-Year-Old Children a Voice in the Design Process},
  year = {2020},
  isbn = {9781450367080},
  publisher = {Association for Computing Machinery},
  address = {New York, NY, USA},
  url = {https://doi.org/10.1145/3313831.3376407},
  doi = {10.1145/3313831.3376407},
  booktitle = {Proceedings of the 2020 CHI Conference on Human Factors in Computing Systems},
  pages = {1--14},
  numpages = {14},
  series = {CHI '20}
}

@inproceedings{flannery2013,
  author = {Flannery, Louise P. and Silverman, Brian and Kazakoff, Elisabeth R. and Bers, Marina U. and Bont\'{a}, Paula and Resnick, Mitchel},
  title = {Designing ScratchJr: support for early childhood learning through computer programming},
  year = {2013},
  isbn = {9781450321134},
  publisher = {Association for Computing Machinery},
  address = {New York, NY, USA},
  url = {https://doi.org/10.1145/2485760.2485785},
  doi = {10.1145/2485760.2485785},
  booktitle = {Proceedings of the 12th International Conference on Interaction Design and Children},
  pages = {1--10},
  numpages = {10},
  location = {New York, New York, USA},
  series = {IDC '13}
}

@article{Kanngiesser2010,
  author = {Kanngiesser, Patricia and Gjersoe, Nuala L. and Hood, Bruce M.},
  title = {The Effect of Creative Labor on Property-Ownership Transfer by Preschool Children and Adults},
  journal = {Psychological Science},
  volume = {21},
  number = {9},
  pages = {1236--1241},
  year = {2010},
  doi = {10.1177/0956797610380701},
  url = {https://doi.org/10.1177/0956797610380701}
}

@inproceedings{xambo2017experience,
  author = {Xamb{\'o}, Anna and Drozda, Brigid and Weisling, Anna and Magerko, Brian and Huet, Marc and Gasque, Travis and Freeman, Jason},
  title = {Experience and Ownership with a Tangible Computational Music Installation for Informal Learning},
  booktitle = {Proceedings of the Eleventh International Conference on Tangible, Embedded, and Embodied Interaction},
  series = {TEI '17},
  year = {2017},
  isbn = {978-1-4503-4676-4},
  location = {Yokohama, Japan},
  pages = {351--360},
  numpages = {10},
  doi = {10.1145/3024969.3024988},
  publisher = {Association for Computing Machinery},
  address = {New York, NY, USA}
}

@article{resnick2009scratch,
  title = {Scratch: programming for all},
  author = {Resnick, Mitchel and Maloney, John and Monroy-Hern{\'a}ndez, Andr{\'e}s and Rusk, Natalie and Eastmond, Evelyn and Brennan, Karen and Millner, Amon and Rosenbaum, Eric and Silver, Jay and Silverman, Brian and Kafai, Yasmin B.},
  journal = {Communications of the ACM},
  volume = {52},
  number = {11},
  pages = {60--67},
  year = {2009},
  publisher = {ACM},
  doi = {10.1145/1592761.1592779}
}

@article{maloney2010scratch,
  title = {The Scratch Programming Language and Environment},
  author = {Maloney, John and Resnick, Mitchel and Rusk, Natalie and Silverman, Brian and Eastmond, Evelyn},
  journal = {ACM Transactions on Computing Education (TOCE)},
  volume = {10},
  number = {4},
  pages = {1--15},
  year = {2010},
  publisher = {ACM New York, NY, USA},
  doi = {10.1145/1868358.1868363}
}

@article{wolz2008scratch,
  author = {Wolz, Ursula and Maloney, John and Pulimood, Sarah Monisha},
  title = { 'scratch' your way to introductory cs},
  year = {2008},
  issue_date = {March 2008},
  publisher = {Association for Computing Machinery},
  address = {New York, NY, USA},
  volume = {40},
  number = {1},
  issn = {0097-8418},
  url = {https://doi.org/10.1145/1352322.1352239},
  doi = {10.1145/1352322.1352239},
  journal = {SIGCSE Bull.},
  month = mar,
  pages = {298--299},
  numpages = {2}
}

@inproceedings{Garner2009Learning,
  author = {Stuart K. Garner},
  title = {Learning to Program from Scratch},
  booktitle = {2009 Ninth IEEE International Conference on Advanced Learning Technologies},
  year = {2009},
  pages = {451--452},
  publisher = {IEEE},
  doi = {10.1109/ICALT.2009.50}
}

@inproceedings{meerbaum2011habits,
  author = {Meerbaum-Salant, Orni and Armoni, Michal and Ben-Ari, Mordechai},
  title = {Habits of programming in Scratch},
  booktitle = {Proceedings of the 16th annual joint conference on Innovation and technology in computer science education},
  pages = {168--172},
  year = {2011},
  publisher = {ACM},
  doi = {10.1145/1999747.1999796}
}

@inproceedings{pane2002using,
  author = {John F. Pane and Brad A. Myers and Leah B. Miller},
  title = {Using HCI techniques to design a more usable programming system},
  booktitle = {Proceedings of IEEE 2002 Symposia on Human Centric Computing Languages and Environments (HCC 2002)},
  year = {2002},
  pages = {198--206},
  address = {Arlington, VA, USA},
  month = {September},
  publisher = {IEEE},
  doi = {10.1109/HCC.2002.1046372}
}

@inproceedings{stahlbauer2020scratch,
  author = {Stahlbauer, Andreas and Kreis, Marvin and Fraser, Gordon},
  title = {Testing Scratch Programs Automatically},
  year = {2020},
  editor = {Felderer, Michael and Hasselbring, Wilhelm and Rabiser, Rick and Jung, Reiner},
  doi = {10.18420/SE2020_42},
  booktitle = {Software Engineering 2020},
  publisher = {Gesellschaft f{\"u}r Informatik e.V},
  address = {Bonn},
  pissn = {1617-5468},
  isbn = {978-3-88579-694-7},
  pages = {139--140}
}

@article{tanrikulu2011users,
  title = {The users who touched the ceiling of scratch},
  author = {Tanrikulu, Elif and Schaefer, Bj{\"o}rn Christian},
  journal = {Procedia-Social and Behavioral Sciences},
  volume = {28},
  pages = {764--769},
  year = {2011},
  publisher = {Elsevier},
  doi = {10.1016/j.sbspro.2011.11.140}
}

@inproceedings{voysey2026agency,
  title={Agency in Child--AI Interaction: A Review of How It Is Conceptualised, Studied, and Supported in HCI},
  author={Voysey, Isobel and Vizgirda, Vidminas and Turner, Sarah and Dias Duran, Leslye Denisse and Pauzi, Zaki and Mavrikis, Manolis and Prunkl, Carina and Zhao, Jun},
  booktitle={Proceedings of the 25th Annual ACM Interaction Design and Children Conference},
  pages={573--587},
  year={2026}
}

@inproceedings{hiniker2017co,
  title = {Co-designing with preschoolers using fictional inquiry and comicboarding},
  author = {Hiniker, Alexis and Sobel, Kiley and Lee, Bongshin},
  booktitle = {Proceedings of the 2017 CHI conference on human factors in computing systems},
  pages = {5767--5772},
  year = {2017},
  doi = {10.1145/3025453.3025588}
}

@article{korfiatis2021participation,
  author = {Korfiatis, Konstantinos and Petrou, Stella},
  title = {Participation and why it matters: children's perspectives and expressions of ownership, motivation, collective efficacy and self-efficacy and locus of control},
  journal = {Environmental Education Research},
  volume = {27},
  number = {12},
  pages = {1700--1722},
  year = {2021},
  publisher = {Taylor \& Francis},
  doi = {10.1080/13504622.2021.1959900}
}

@inproceedings{yip2014role,
  author = {Yip, Jason and Clegg, Tamara and Ahn, June and Bonsignore, Elizabeth and Gubbels, Michael and Rhodes, Emily and Lewittes, Becky},
  title = {The Role of Identity Development within Tensions in Ownership of Science Learning},
  booktitle = {Learning and Becoming in Practice: The International Conference of the Learning Sciences ({ICLS}) 2014},
  year = {2014},
  publisher = {International Society of the Learning Sciences},
  address = {Boulder, CO},
  url = {https://repository.isls.org/handle/1/1110},
  volume = {1},
  pages = {174--181}
}

@inproceedings{guha2004mixing,
  author = {Guha, Mona Leigh and Druin, Allison and Chipman, Gene and Fails, Jerry Alan and Simms, Sante and Farber, Allison},
  title = {Mixing ideas: a new technique for working with young children as design partners},
  year = {2004},
  isbn = {1581138792},
  publisher = {Association for Computing Machinery},
  address = {New York, NY, USA},
  doi = {10.1145/1017833.1017838},
  booktitle = {Proceedings of the 2004 Conference on Interaction Design and Children},
  pages = {8--15},
  numpages = {8},
  location = {Maryland, USA},
  series = {IDC '04}
}

@article{Hill1997Guide,
  author = {Hill, Clara E. and Thompson, Barbara J. and Williams, Elizabeth Nutt},
  title = {A guide to conducting consensual qualitative research},
  journal = {The Counseling Psychologist},
  volume = {25},
  number = {4},
  pages = {517--572},
  year = {1997},
  doi = {10.1177/0011000097254001},
  url = {https://journals.sagepub.com/doi/10.1177/0011000097254001}
}

@article{Hill2005Consensual,
  author = {Hill, Clara E. and Knox, Sarah and Thompson, Barbara J. and Williams, Elizabeth Nutt and Hess, Shirley A. and Ladany, Nicholas},
  title = {Consensual qualitative research: An update},
  journal = {Journal of Counseling Psychology},
  volume = {52},
  number = {2},
  pages = {196--205},
  year = {2005},
  doi = {10.1037/0022-0167.52.2.196},
  url = {https://doi.apa.org/doi/10.1037/0022-0167.52.2.196}
}

@article{murtaza2026language,
  title={When Language Excludes: Linguistic Ostracism, Psychological Ownership, and Destructive Voice Behavior},
  author={Murtaza, Ghulam and Khan, Rahman and Rofcanin, Yasin and Zeshan, Muhammad},
  journal={Human Resource Management Journal},
  year={2026},
  publisher={Wiley Online Library}
}

@article{cocieru2019dark,
  author = {Cocieru, Ovidiu C. and Lyle, Matthew C. B. and Hindman, Lauren C. and McDonald, Mark A.},
  title = {The `Dark Side' of Psychological Ownership during Times of Change},
  journal = {Journal of Change Management},
  volume = {19},
  number = {4},
  pages = {266--282},
  year = {2019},
  publisher = {Taylor \& Francis},
  doi = {10.1080/14697017.2019.1584121},
  url = {https://www.tandfonline.com/doi/abs/10.1080/14697017.2019.1584121}
}

@article{alhumaidan2018co,
  title = {Co-designing with children a collaborative augmented reality book based on a primary school textbook},
  author = {Alhumaidan, Haifa and Lo, Kathy Pui Ying and Selby, Andrew},
  journal = {International Journal of Child-Computer Interaction},
  volume = {15},
  pages = {24--36},
  year = {2018},
  publisher = {Elsevier},
  doi = {10.1016/j.ijcci.2017.11.005}
}

@article{falkenberg2020creating,
  title = {Creating digital musical instruments with and for children: Including vocal sketching as a method for engaging in codesign},
  author = {Falkenberg, Kjetil and Lindetorp, Hans and Latupeirissa, Adrian Benigno and Frid, Emma},
  journal = {Human Technology},
  volume = {16},
  number = {3},
  pages = {348--371},
  year = {2020},
  doi = {10.17011/ht/urn.202011256768}
}

@inproceedings{ali2024constructing,
  title = {Constructing dreams using generative AI},
  author = {Ali, Safinah and Ravi, Prerna and Williams, Randi and DiPaola, Daniella and Breazeal, Cynthia},
  booktitle = {Proceedings of the AAAI Conference on Artificial Intelligence},
  volume = {38},
  number = {21},
  pages = {23268--23275},
  year = {2024},
  doi = {10.1609/aaai.v38i21.30374}
}

@inproceedings{druga2025scratch,
  title = {Scratch Copilot: Supporting youth creative coding with AI},
  author = {Druga, Stefania and Ko, Amy J},
  booktitle = {Proceedings of the 24th Interaction Design and Children},
  pages = {140--153},
  year = {2025},
  doi = {10.1145/3713043.3727051}
}

@article{druin2010children,
  title = {Children as codesigners of new technologies: Valuing the imagination to transform what is possible},
  author = {Druin, Allison},
  journal = {New directions for youth development},
  volume = {2010},
  number = {128},
  pages = {35--43},
  year = {2010},
  publisher = {Wiley Online Library},
  doi = {10.1002/yd.373}
}

@article{kargin2026ai,
  title={AI Literacy With Gifted Children: Iterative Co-Design and Critical Multimodal Practices},
  author={Karg{\i}n, Tolga and Karata{\c{s}}, Arda},
  journal={Reading Research Quarterly},
  volume={61},
  number={2},
  pages={e70103},
  year={2026},
  publisher={Wiley Online Library}
}

@inproceedings{tandon2026prompting,
  title={Prompting play: AI-generated design through the eyes of a child},
  author={Tandon, Chandni and Monga, Charu},
  booktitle={Eighth International Conference on Image, Video Processing, and Artificial Intelligence (IVPAI 2026)},
  volume={14276},
  pages={107--112},
  year={2026},
  organization={SPIE}
}

\clearpage

\appendix

\section{Participant Demographics and Group Assignments Across Sessions}
\begin{table}[htbp]
\centering
\label{app:participant_sessions}
\Description{Table detailing participant pseudonyms, genders, ages or roles, group assignments across five sessions, and interview participation. It lists 15 child participants, four facilitators, and 13 observers including teen volunteers.}
\begin{tabular}{lcccccccc}
\toprule
\textbf{PId} & \textbf{Gender} & \textbf{Age / Role} & \textbf{Session 1} & \textbf{Session 2} & \textbf{Session 3} & \textbf{Session 4} & \textbf{Session 5} & \textbf{Interview} \\
\midrule
David       & m & 6           & G1       & G2       & --       & G2       & --       & -- \\
Hamin       & m & 8           & G3       & G3       & --       & G1       & --       & -- \\
Siloh       & f & 9           & G2       & G2       & --       & G3       & --       & -- \\
Marcos      & m & 8           & --       & G3       & --       & G3       & --       & -- \\
Junia       & f & 7           & --       & G3       & --       & G1       & --       & -- \\
Isaac       & m & 9           & --       & G1       & --       & G2       & --       & -- \\
Sarah       & f & 7           & --       & G1       & G3       & --       & G1       & Interviewee \\
Elizabeth   & f & 10          & --       & --       & G2       & --       & --       & Interviewee \\
Rachel      & f & 7           & --       & --       & G1       & G4       & G3       & Interviewee \\
Micah       & m & 9           & --       & --       & G1       & --       & G2       & Interviewee \\
Caleb       & m & 7           & --       & --       & G2       & --       & --       & Interviewee \\
Miriam      & f & 8           & --       & --       & G3       & G4       & G1       & Interviewee \\
Josiah      & m & 6           & --       & --       & G3       & --       & G3       & Interviewee \\
Lydia       & f & 10          & --       & --       & G1       & --       & --       & Interviewee \\
Gideon      & m & 11          & --       & --       & G2       & --       & G2       & Interviewee \\
\midrule
Esther (F)  & f & Grad.       & G1       & G3       & G3       & G3       & G2       & Interviewer \\
Ethan (F)   & m & Grad.       & G3       & G1       & G1       & G4       & G1       & -- \\
Amy (F)     & f & Grad.       & G2       & G2       & G2       & G2       & G3       & -- \\
Grace (F)   & f & Grad.       & Overseer & Overseer & Overseer & Overseer & Overseer & Interviewer \\
\midrule
Joy (O)     & f & Undergrad.  & G1       & --       & --       & --       & --       & -- \\
Noa (O)     & f & Undergrad.  & G1       & G1       & --       & G4       & --       & Interviewee \\
Salome (O)  & f & Undergrad.  & G3       & --       & --       & G2       & G3       & Interviewee \\
Maya (O)    & f & Undergrad.  & G2       & --       & G2       & G1       & G2       & -- \\
Abigail (O) & f & Undergrad.  & --       & G2       & --       & G3       & --       & Interviewee \\
Jordan (O)  & m & Undergrad.  & --       & G3       & --       & G1       & --       & Interviewee \\
Noelle (O)  & f & Undergrad.  & --       & G2       & --       & --       & --       & -- \\
Megumi (O)  & f & Undergrad.  & --       & --       & G2       & --       & G3       & Interviewee \\
Eden (O)    & f & Undergrad.  & --       & --       & G1       & --       & --       & Interviewee \\
Deborah (O) & f & Undergrad.  & --       & --       & G1       & --       & --       & Interviewee \\
Rebeca (O)  & f & Undergrad.  & --       & --       & G3       & --       & G1       & Interviewee \\
Zion (O)    & m & Teen vol.   & --       & --       & G3       & --       & G1       & -- \\
Sarang (O)  & f & Teen vol.   & --       & G3       & --       & --       & --       & Interviewee \\
\bottomrule
\end{tabular}
\end{table}

\section{Qualitative Codebook: Definitions and Representative Examples}
\begin{table*}[tp]
\centering
\small 
\Description{A qualitative codebook for analyzing child-AI co-design sessions, containing 35 codes across three columns: Code, Definition, and Example. Key codes include Adult assistance, Adult-child collaboration, AI Blackbox, AI-child collaboration, Ambiguity, Authorship, Autonomous agency, Autonomy, Convenience, Design process scaffold, Directional agency, Distancing AI, Engagement, Iterative process, Labor-based contribution, Lowered technical threshold, Mental model on AI, Mismatch, Nervous waiting, Participant-suitable language, Peer collaboration, Playful perception, Positive perception, Preference for Tangibility, Preferences, Proximal Scrutiny, Semantic debugging, Systemic Friction, Taking control, Troubleshoot with multimodality, Unlimited design freedom, Utility-driven preference, Visual aesthetic mismatch, Visual agency, and Visual realization. Each entry pairs the code with an operational definition and a representative in-session or interview quote from participants.}
\label{appendix:codebook}
\renewcommand{\tabularxcolumn}[1]{m{#1}}
\setlength{\tabcolsep}{5pt}
\renewcommand{\arraystretch}{0.9}
\fontsize{8pt}{9pt}\selectfont 
\begin{tabularx}{\textwidth}{|m{2cm}|m{5.1cm}|X|}
\hline
\textbf{Code} & \textbf{Definition} & \textbf{Example} \\
\hline
Adult assistance & Support from adults to refine prompts, translate ideas, or manage technical tasks. & ``because they [adults] can help me be more specific'' (Gideon-INT/05-12-2026) \\
\hline
Adult-child collaboration & Recognition of a joint effort between the child and the adult. & ``I would say me and the adult technically made it.'' (Elizabeth-INT/05-12-2026) \\
\hline
AI Blackbox & A lack of understanding regarding the internal mechanisms of AI. & ``I don't know if I can if I would remember \dots\ how it works'' (Miriam-INT/05-12-2026) \\
\hline
AI-child collaboration & Recognition of a joint effort between the child and the AI. & ``I would say me and the AI technically made it.'' (Elizabeth-INT/05-12-2026) \\
\hline
Ambiguity & Instances where a child's natural language prompt contains abstract ideas. & ``It wasn't bad, like the merch is slim'' (Caleb-DS3/04-28-2026) \\
\hline
Authorship & Belief that they are the primary creator or owner. & ``Because I'm the one who did all the work'' (Sarah-INT/05-12-2026) \\
\hline
Autonomous agency & Expressed preference for performing tasks independently and/or maintaining control. & ``I still like doing it by myself.'' (Gideon-INT/05-12-2026) \\
\hline
Autonomy & Desire or effort to act independently. & ``But at the same time I got want to do it by myself.'' (Elizabeth-INT/05-12-2026) \\
\hline
Convenience & The perceived ease and efficiency provided by the AI (or other tools). & ``She said she liked that it codes for her/us'' (Maya (O)-DS1/04-09-2026) \\
\hline
Design process scaffold & Adult facilitators helping children pause or reflect on broader design processes. & ``Y'all should play the same first though\dots'' (Ethan (F)-DS5/05-05-2026) \\
\hline
Directional agency & Sense of control derived from giving specific instructions. & ``it's still fun to tell it [AI] what to do'' (Gideon-INT/05-12-2026) \\
\hline
Distancing AI & Viewing the AI as a separate, distinct entity. & ``Used more impersonal commands \dots\ referred to AI as `it'\,'' (Noa (O)-DS1/04-09-2026) \\
\hline
Engagement & Active involvement, focus, and/or sustained interest during the session. & ``Then in the process \dots\ she showed great interest in it'' (Amy (F)-DS1/04-09-2026) \\
\hline
Iterative process & Continuously refining a project by providing natural language instructions. & ``you can basically type in improvements that you can do'' (Micah-INT/05-12-2026) \\
\hline
Labor-based contribution & Recognition of ownership based on work distribution (drawing, ideating). & ``Probably I like drew the background but then [Micah] designed the beetle\dots'' (Lydia-INT/05-12-2026) \\
\hline
Lowered technical threshold & Reduction of technical barriers (e.g., syntax, typing, programming). & ``because I couldn't do without coding and I don't know how to code'' (Elizabeth-INT/05-12-2026) \\
\hline
Mental model on AI & How participants conceptualize and explain their understanding of AI / vibe coding. & ``[AI made it] by knowing the information that we made'' (Miriam-INT/05-12-2026) \\
\hline
Mismatch & When AI output does not align with the child's specific expectation. & ``I thought we were going to put it in the face side of the forest\dots'' (Gideon-DS5/05-05-2026) \\
\hline
Nervous waiting & Anxiety experienced while waiting for the AI to display visual components. & ``[Siloh said] Please work \dots\ please work \dots'' (Maya (O)-DS1/04-09-2026) \\
\hline
Participant-suitable language & Noting when AI output is not appropriate or understandable for children. & ``[David] also had no idea what the language was saying'' (Esther (F)-DS1/04-09-2026) \\
\hline
Peer collaboration & Preference for working with peers rather than adults or alone. & ``I would just like doing it by myself or like with a friend.'' (Micah-INT/05-12-2026) \\
\hline
Playful perception & Entertaining reaction to AI outcomes, errors, or unexpected results. & ``laughed when it didn't add violin sound'' (Maya (O)-DS1/04-09-2026) \\
\hline
Positive perception & Expressions of excitement, satisfaction, or approval regarding the AI. & ``[Hamin] was generally satisfied with the app and overall liked Gemini'' (Ethan (F)-DS1/04-09-2026) \\
\hline
Preference for Tangibility & Desire for physical, hands-on interaction with tangible materials. & ``[David] was much more interested in the physical materials'' (Esther (F)-DS1/04-09-2026) \\
\hline
Preferences & Expressed preference for one modality/approach over another. & ``talking over typing'' (Esther (F)-DS2/04-23-2026) \\
\hline
Proximal Scrutiny & Perceived benefit in being physically close to and intimately involved with artifact. & ``[with vibe coding] I get to see it close to me'' (Lydia-INT/05-12-2026) \\
\hline
Semantic debugging & Strategies of using natural language to fix errors or align output with intent. & ``[Siloh said] First we will make the shape, then we will fix the color'' (Maya (O)-DS1/04-09-2026) \\
\hline
Systemic Friction & Difficulty or frustration experienced during interaction (waiting, errors). & ``if it was quicker we would get to know more fun things'' (Sarah-INT/05-12-2026) \\
\hline
Taking control & Instances of children taking control over tasks from adults (or vice versa). & ``[Hamin] tried to type himself'' (Ethan (F)-DS1/04-09-2026) \\
\hline
Troubleshoot with multimodality & Using various input types or feedback modalities to resolve output issues. & ``At one point [David] did use the microphone to input what [David] wanted\dots'' (Esther (F)-DS1/04-09-2026) \\
\hline
Unlimited design freedom & Perception that participants can creatively express themselves without restrictions. & ``Because it's fun \dots\ and also you can do whatever you want.'' (Miriam-INT/05-12-2026) \\
\hline
Utility-driven preference & Preference for AI based on its perceived usefulness or practical outcome. & ``I didn't like that [non-game], but the game one I liked\dots'' (Josiah-INT/05-12-2026) \\
\hline
Visual aesthetic mismatch & Discrepancy between visual expectation and aesthetic output satisfaction. & ``how it works is good. Amazing. But how it looks is, it looks kind of weird.'' (Micah-INT/05-12-2026) \\
\hline
Visual agency & Child's expressed intent or ability to control, modify, or direct visual elements. & ``[David] seemed more satisfied when the AI design physically looked like origami'' (Noa (O)-INT/05-12-2026) \\
\hline
Visual realization & Seeing the final visual result of an idea. & ``I feel like seeing the product definitely the best part'' (Elizabeth-INT/05-12-2026) \\
\hline
\end{tabularx}
\end{table*}

\clearpage
\section{Questions for Post-Session Interview with Child Participants}
\label{appendix:questions}
\textbf{Part 1: Perceptions of vibe coding}
\newline
Q1. ``If someone walked in, looked at this project on the screen, and asked you who made it, what would you say?''
\newline
Q2. ``How did [response from Q1] make it?''

Follow-up:
Q2-1. If they mention only one of computer, oneself, peer, or adult, ask about the other subject's contribution as well.
\newline
Q3. ``What was your favorite and least favorite part of using vibe coding?''

Follow-up:
Q3-1. Reason for favorite/least favorite part
\newline
Q4. ``If we do vibe coding again at \textit{KidsTeam UW}, what would you want to make with it in the future?''

Follow-up:
Q4-1. If they mention a game, ask them what type of game.
\newline
\textbf{Part 2: Vibe coding experience, perceived AI proficiency and programming experience}
\newline
Note: For Q5 and Q6, we used a physical sheet of paper displaying large numbers from 1 to 5. Children placed their hand directly on the number they chose. For online sessions, children used their fingers to indicate a number.
\newline
Q5. ``Would you like to do vibe coding again? 1 is like never! And 5 is definitely!'' (Only for children who did not attend DS5, where we asked this question at the end of the session)

Follow-up:
Q5-1. ``What made you feel that way?''
\newline
Q5-2. If they mention a specific aspect that either (a) makes them want to do it again, or (b) not want to do it again, ask them if they would change their mind if that part got solved.
\newline
Q6. ``How much do you feel you know about AI? 1 is I have no idea what AI is, 5 is I know exactly what AI is!''

Follow-up:
Q6-1. If they demonstrate confidence in AI, ask them what they think AI is.
\newline
Q7. ``Have you ever learned or tried other programming tools, like Scratch or Python?''

Follow-up:
Q7-1. ``Which coding tool did you learn before?''
\newline
The two questions below were only for children who answered yes to Q7:
\newline
Q7-2. ``What do you think is the biggest difference between vibe coding and the coding you did before?''
\newline
Q7-3. ``Which one do you prefer? Why?''
\newline
\textbf{Part 3: Collaborative dynamic, power balance, and AI-child collaboration}
\newline
Protocol: We showed the Google Slide with the visual figures. The yellow character was named after the child, and the blue character was named after the adult researcher. A movable star icon was placed in the middle and the child could either use the mouse to move it around or simply point on the screen for the researcher to move the star as shown in Figure \ref{fig:interview}.
\newline
Q8. Scenario Prompt: ``Imagine we are making a computer game next time at \textit{KidsTeam UW}. We have two ways to do it. First, we do vibe coding again, and we talk to Gemini together. Or, you draw your idea, and you give it to me. I take it home, program it, and bring back the finished game for you to play later. Which way do you like more?''

Follow-up:
Q8-1. ``Why is that choice better for you?''
\newline
Q9. Scenario: ``During our sessions, you shared your ideas, and sometimes I helped type them into the computer so Gemini could understand. Next time, would you want to type the words yourself, or would you like to have an adult helper there to help you talk to Gemini better?''

Follow-up:
Q9-1. If they do prefer having an adult around, which part they would like to get help for.
\newline
Q10. Scenario: ``When you were vibe coding, did it feel like the computer was magically reading your mind, or did you have to work really hard to make it listen?''

Follow-up:
Q10-1. If ``Reading my mind'': ``Did the computer ever surprise you by adding something you did not even ask for? Did you keep it or change it?''

Q10-2. If ``Worked really hard'': ``What was the hardest part about getting the computer to understand your idea?''

\section{Gemini Canvas Pre-prompts for Each Session}
\label{appendix:prompt}
Each group's Gemini chat began with the pre-prompt for that session. DS4 did not use vibe coding.

\subsection*{DS1: The Magical Sound Box}
In my next message, I will provide an image of a box that generates sound when its button is pressed. Please wait until you receive it. Once I send the image, first write a detailed PRD for an interactive web app based on it. After the PRD is ready, build the web app using Canvas strictly following that PRD, and show me the working result.

\subsection*{DS2: The Secret Egg}
I am about to provide an image of a magical egg. Do not generate the final app until I provide the image. Once I upload the image, please follow these steps:\\
1. Draft a PRD: Create a detailed Product Requirements Document for an interactive web app based on the features in the image.\\
2. Build the App: Immediately after the PRD, use the Gemini Canvas code editor to build a fully functional web app based on that document.\\
3. Tone Constraint: Every piece of text (from the PRD to the buttons in the app) must be written for children aged 6 to 11. Use zero technical jargon and keep explanations fun, simple, and clear.\\
4. Interaction: Ensure the app is interactive and reflects the physical controls. Please acknowledge that you are ready and waiting for the image.

\subsection*{DS3: Teleportation}
I am about to provide an image of two scenes and a character who teleports back and forth between the two spaces. Please do not generate the final app until I have uploaded the image. Once I provide it, please follow these steps:\\
1. Draft a PRD: Create a detailed Product Requirements Document for an interactive web app based on the features shown in the image.\\
2. Build the App: Immediately following the PRD, use the Gemini Canvas code editor to build a fully functional web app based on that document.\\
3. Tone Constraint: All text, from the PRD to the buttons in the app, must be written for children aged 6 to 11. Use zero technical jargon and keep all explanations fun, simple, and clear.\\
4. Interaction: Ensure the app is interactive and accurately reflects the physical controls seen. Please acknowledge that you are ready and waiting for the image.\\
5. Formatting: Ensure all output text is organized using numbered or bulleted lists with emojis, making it highly visible and easy for children to read.

\subsection*{DS5: Game Vibes Only}
20-Second Item Sprint\\
Role: Act as a Creative Game Developer and Visual Analyst. Your goal is to transform the provided images and descriptions into a functional ``Item Hunt'' game for children (ages 6 to 11).\\
The Workflow (Step-by-Step):\\
Visual Analysis: Before writing any code, describe the images in detail. Identify Player 1, Player 2, the Good Item (positive collectible), and the Bad Item (negative collectible). Identify their exact colors, shapes, and unique features, as well as the background's environment.\\
Draft a PRD: Create a short checklist for the 20-second ``Sprint'' logic, the auto-despawn system, and the sound effects.\\
Clarification Check: Ask questions back if anything is unclear or vague, especially regarding the image details, which item is Good/Bad, or visual fixes, before proceeding to build.\\
Build the App: Build a lightweight, single-screen game in the Canvas code editor. Use your detailed analysis to draw everything as accurately as possible using JavaScript Canvas.\\
Technical Requirements:\\
CRITICAL: Visual Fidelity: This is the most important instruction. The game must look as much like the provided images as technically possible. You must procedurally draw the exact HEX colors and unique structural details you identified during the analysis phase.\\
The 20-Second Sprint: The game timer is strictly 20 seconds.\\
High-Density Spawning \& Auto-Despawn: Maintain exactly 5 Good Items (+10 pts) and 3 Bad Items ($-$5 pts) on the screen at all times.\\
Despawn Logic: Each item must have a limited lifetime (e.g., 3 to 4 seconds). If not collected within this time, it must disappear and immediately respawn in a new random location to keep the game active.\\
Audio \& Sound Effects (Synthesized): Use the Web Audio API to generate sounds. Trigger a bright ``Ding'' for Good Items, a low ``Boing'' for Bad Items, and a ``Fanfare'' when the timer hits zero.\\
Stability: Use an onload check for the background to ensure no black screen issues.\\
UI, Celebration \& Replay: Show Score Counters and a 20-second Countdown. Trigger a Party Popper (Confetti) animation for the winner. Include a ``Play Again'' button that resets the round instantly.\\
Controls \& Variables: P1 = WASD \textbar{} P2 = Arrow Keys. Define PlayerSpeed, ItemLifetime, and GameDuration (20) at the top of the code.\\
Tone \& Formatting Constraints (For the Children):\\
The Chat Response: 2 to 3 bullet points with emojis only.\\
Dynamic Interaction: Start by saying what you loved about their drawings.\\
Please acknowledge that you are ready and waiting for the images and item explanations to begin!


\end{document}